\pdfoutput=1
\documentclass[11pt]{article}
\PassOptionsToPackage{dvipsnames}{xcolor}
\usepackage[margin=1in]{geometry}
\usepackage{amsmath,amssymb,amsthm,mathtools}
\usepackage{booktabs,enumitem,tabularx}
\usepackage{graphicx}
\usepackage{adjustbox}
\usepackage{float}
\usepackage{tikz}\usetikzlibrary{arrows.meta,positioning}
\usepackage[dvipsnames]{xcolor}
\usepackage[colorlinks=true,linkcolor=BrickRed,citecolor=MidnightBlue,urlcolor=MidnightBlue]{hyperref}
\usepackage[capitalize]{cleveref}
\usepackage[skip=6pt plus1pt, indent=0pt]{parskip}

\newcommand{\Om}{\Omega}
\newcommand{\Xib}{\Xi}
\newcommand{\Pit}{\widetilde{\Pi}}
\newcommand{\Bt}{\widetilde{B}}\newcommand{\Ut}{\widetilde{U}}\newcommand{\Pst}{\widetilde{\Psi}}\newcommand{\psit}{\widetilde{\psi}}\newcommand{\Tt}{\widetilde{T}}

\newcommand{\bw}{w}

\newcommand{\bPi}{\Pi}
\newcommand{\btPi}{\widetilde{\Pi}}

\newcommand{\R}{\mathbb{R}}\newcommand{\E}{\mathbb{E}}\newcommand{\Tr}{\operatorname{Tr}}
\newcommand{\half}{1/2}\newcommand{\ihalf}{-1/2}\newcommand{\wt}[1]{\widetilde{#1}}

\usepackage{float}
\newcommand{\citep}[1]{\cite{#1}}
\DeclareMathOperator{\Var}{Var}\DeclareMathOperator{\Cov}{Cov}
\DeclareMathOperator{\polar}{polar}
\newtheorem{theorem}{Theorem}\newtheorem{proposition}{Proposition}
\newtheorem{lemma}{Lemma}\newtheorem{corollary}{Corollary}
\theoremstyle{remark}\newtheorem{remark}{Remark}
\title{\bfseries On the Geometry of Signal-Driven Allocations:\\
Between Mean-Variance and Isotropy\thanks{This paper develops and extends the framework introduced in the working paper \emph{Basis Immunity}~\protect\cite{BasisImmunity}, which contains earlier versions of the Isotropic-Mean and of IRMV.}
}

\author{Louis Jeannerod\\{\small [80] Technologies SAS}\\{\small\texttt{ljeannerod@80.io}}
\and Maxime Lapides\\{\small [80] Technologies SAS}\\{\small\texttt{mlapides@80.io}}
\and Florent Segonne\\{\small WorkMotion}\\{\small\texttt{quantbasics101@gmail.com}}
}
\date{{[80]} Working Paper\\[0.3em] December 2026}

\begin{document}\maketitle

\begin{abstract}

Mean-Variance portfolios constructed from predictive signals are notoriously fragile: correlated signal errors are amplified by inverse covariances, concentrating risk on the modes most exposed to mis-specification. Several allocations have been proposed to make signal-driven portfolios more robust, each derived from its own argument and written in its own coordinates, which makes them hard to compare. We show that they can be interpreted as points of one geometry. In whitened coordinates a strategy linear in the signals is a single matrix, whose norm is its risk and whose alignment with the normalized predictability matrix is its expected return, and diversification, measured by the anisotropy or by an effective number of bets, no longer depends on the asset basis.


In this setting, Mean-Variance, Eigenrisk Parity (ERP), the Geometric-Mean allocation and Principal Portfolios differ by their frame and by the weights they place in it, relative to the canonical directions and correlations of the predictability matrix. The isotropic allocations are the partial isometries. The best-aligned one, the Isotropic-Mean, extends ERP to more signals than assets, removes its dependence on the asset basis, and coincides with Principal Portfolios when the bounding ball is drawn in whitened coordinates. Between Mean-Variance and the Isotropic-Mean, a family of allocations trades expected return against diversification; each member reduces to $n$ scalar equations, cubics for Isotropy-Regularized Mean-Variance (IRMV).

The results are stated in population, under Gaussian assumptions and with the covariances and the predictability taken as known. They are illustrated on a worked example and make no claim on out-of-sample performance.
\end{abstract}
\noindent\emph{Keywords:} portfolio construction; canonical correlation; isotropy; risk parity; principal portfolios;
effective number of bets; polar decomposition.

\newpage
\section{Introduction}\label{sec:intro}

Quantitative portfolio construction ultimately rests on one difficult trade-off: translating noisy predictive signals about future returns into positions while keeping risk under control. The classical solution, Markowitz Mean-Variance optimization~\cite{Markowitz}, is theoretically sound but notoriously fragile in practice. Small perturbations to expected-return or covariance inputs are commonly amplified into extreme and unstable weights: large swings in the allocation, corner solutions, and out-of-sample behaviour that bears little resemblance to the backtest~\cite{Michaud,Stevens}.

The problem sharpens in signal-driven strategies where positions $w=L^\top s$ are linear in predictive signals $s$, where the operator $L$ is constant through time. Mean-Variance (MV) then takes approximately the schematic form:
\begin{equation}
  w_{\mathrm{MV}} \;\propto\; \Om^{-1}\,\Pi\,\Xib^{-1}\,s,
  \label{eq:mv-schematic}
\end{equation}
where $\Om$ is the return covariance, $\Xib$ the signal covariance, $\Pi$ the cross-covariance between returns and signals, and $s$ the current signal realization\footnote{
We work in an idealized Gaussian framework where returns $r\in\R^n$ and signals $s\in\R^m$ are jointly normal and centered. See \cref{sec:stage} for the full derivation.
}.

Three matrices must now be estimated from finite samples. Their size grows quadratically with the number of assets and signals, for a sample length limited by how long markets can be considered stationary. Two of them are inverted, which amplifies the estimation error carried by their smallest eigenvalues, and the third, $\Pi$, is the hardest to estimate, since predictability is weak and its entries are small relative to their sampling noise. All three also drift as market conditions change.

Besides, even when those are well estimated, errors in the signal realization are amplified in three steps, from right to left in \eqref{eq:mv-schematic}. First, $\Xib^{-1}$ spreads errors across correlated signals: in a high-dimensional signal space with substantial cross-correlation, a mistake in one signal contaminates many others. Second, the predictability matrix $\Pi$ transmits those corrupted signals across every asset it couples them to. Third, $\Om^{-1}$ exploits asset correlations to reduce variance, concentrating the portfolio on narrow bets that are precisely the most exposed to the errors just amplified. This \emph{compounding} chain, where errors multiply in signal space, spread, then multiply again in asset space, is a geometric mechanism behind the well-documented instability of optimized portfolios. It is the starting point of this paper. 

Practitioners are well aware of those limitations and typically respond with thoughtful fixes, such as shrinkage estimators, weight constraints, turnover penalties, and robust reformulations. These limit the damage but rarely change the geometry that produces it. On the research side, the literature falls broadly into three strands:

$\bullet$ The first uses random-matrix theory to separate signal from noise in the sample covariance spectrum: eigenvalues inside the Mar\v{c}enko--Pastur bulk~\cite{MP} are flattened and those outside retained~\cite{Laloux1999,Plerou1999}, a programme since refined into optimal nonlinear shrinkage~\cite{LP2011,LedoitWolf2012,BBP} and its cross-validated estimation~\cite{LBP2025}, and extended to cross-covariances~\cite{BBPcross} and nonstationary systems~\cite{TanZohren,Bongiorno}. A parallel line of work studies the instability of the eigen\emph{vectors} rather than the eigenvalues~\cite{AllezBouchaud,BBPoverlaps,FleetingModes}; when directions are unresolvable, only the subspace they span remains stable~\cite{AllezBouchaud,SzwagierPennec}.

$\bullet$ A second strand changes the variance criterion for another risk measure: e.g. diversification ratios~\cite{ChoueifatyCoignard2008}, risk budgeting and risk parity~\cite{BruderRoncalli2012}, and entropy-based effective-number-of-bets measures~\cite{Meucci2009,Meucci2015}. They typically determine an optimal allocation $w$ from the covariance alone, and each is defined relative to a chosen basis. That choice is not innocent: a portfolio maximally diversified in one basis can be maximally concentrated in another~\cite{Meucci2015, Benichou}, so diversification is not invariant under a redefinition of the ``fundamental'' assets. 

$\bullet$ Finally, a third strand acts on the allocation itself rather than on its inputs, directly reshaping the geometry of the compounding chain:
\\\hspace*{1.5em} - \emph{Eigenrisk Parity} (ERP), introduced by~\cite{Benichou} under the banner of Agnostic Risk Parity, equalizes risk contribution across uncorrelated modes. By whitening both the return and signal spaces, ERP eliminates the directional bias that allows errors to compound and offers resilience to ``unknown unknowns'', notably in trend-following. 
It was designed for the balanced case with as many signals as assets and does not extend directly to the more common setting where signals outnumber assets. More subtly, the proximity argument used in ERP, applied in whitened coordinates, gives solutions closer to Mean-Variance (at the expense of symmetry) as noted in~\cite{QuantBasics101}, leaving the choice of isotropic basis unresolved. And once a fully isotropic allocation is enforced, all information about which modes are more predictable than others is discarded, and the portfolio is deliberately blind to signal strength.
\\\hspace*{1.5em} - \emph{Principal Portfolios}~\cite{KMP} take a different route: rather than equalizing risk, they replace the variance constraint with a worst-case bound over all signal realizations within a norm ball. The resulting allocation is robust by construction, but its definition depends on the basis in which the bounding sphere is drawn.

Both methods are effective, but have limitations. Neither is invariant under a general redefinition of the assets: the symmetric square roots of ERP and the bounding sphere of Principal Portfolios are tied to the basis in which they are written, so the same construction applied to the same strategy in different coordinates gives a different allocation (\cref{sec:ERP,sec:PP}). And ERP is \emph{binary}: a practitioner who trusts some signals more than others has no dial to turn\footnote{Principal Portfolios have one, the exponent of a Schatten norm together with a truncation of the spectrum~\cite[Proposition~11]{KMP}, defined in the same basis as the bounding sphere.}.

These limitations become tractable after an appropriate change of variables. In whitened coordinates, any signal-linear allocation $w=L^\top s$ is reparametrized as a single matrix $T$ that absorbs the two covariances symmetrically, $\Om^{\half}$ on the return side and $\Xib^{\half}$ on the signal side, and gathers in one object the part of the compounding chain that depends on the allocation. There, the risk is the norm of $T$ and the expected return is its alignment with the whitened predictability $\Pit=\Om^{\ihalf}\Pi\,\Xib^{\ihalf}$ (\cref{sec:stage}).

In these coordinates, any allocation $T$ decomposes into $n$ orthonormal portfolios along its own singular directions. For a generic $L$, these directions are tied to the allocation itself and change when $L$ changes. The matrix $\Pit$ defines a privileged set of directions, the \emph{canonical portfolios} of~\cite{FTZ}, that depend only on the signal--return relationship, not on any particular allocation. Each captures one independent axis of predictability, and the associated canonical correlation $\psit_k$ measures its strength. 
The Mean-Variance solution aligns with these intrinsic directions, weighting each in proportion to its canonical correlation (as shown in~\cite{FTZ}), and, as we show below, so do several other allocations.

The main contribution of this paper is a unification: in these coordinates, allocations that were derived separately and from different arguments become points of one geometry, and what each of them assumes about the predictability is explicit. More precisely:

\begin{enumerate}
\item \emph{Geometry:} risk, return and diversification are intrinsic functions of $T$, and Mean-Variance, ERP, Principal Portfolios and the allocations introduced below are distinguished by how their singular directions and weights relate to the canonical directions and correlations of $\Pit$ (\cref{sec:stage,sec:allocations}).
\item \emph{Isotropy:} the isotropic allocations are the partial isometries, and the best-aligned one, denoted the Isotropic-Mean (IM), extends ERP to $m\ge n$, removes its dependence on the asset basis, and coincides with Principal Portfolios (PP) when the bounding ball is drawn in whitened coordinates (\cref{sec:IsotropicApps}).
\item \emph{Between Isotropy and Mean-Variance:} we introduce a family of allocations between Mean-Variance and the Isotropic-Mean, obtained by imposing a floor on an effective number of bets. Each choice of measure gives a member that remains aligned with the canonical portfolios and reduces to $n$ independent scalar equations. The one we study in detail, Isotropy-Regularized Mean-Variance (IRMV), bounds the anisotropy of the allocation and reduces to $n$ scalar cubics (\cref{sec:IRMV}). A second dial turns the frame from that of ERP to the canonical one, and the two together cover the allocations between Mean-Variance, the Isotropic-Mean and an anchor such as ERP (\cref{sec:frame-dial,sec:two-budgets}).
\item \emph{What each allocation uses:} the allocations are ordered by what they take from the data, from the two covariances alone to the symmetric part of $\Pit$, its frame and its spectrum, and we give the conditions under which an allocation that does not use $\Pi$ attains the Isotropic-Mean (\cref{sec:PP,sec:reconcile,tab:uses}).
\end{enumerate}

For the sake of clarity, it is important to state from the start the limitations of the unification: by working in whitened coordinates, we define a geometry that is exact in population, that is, when the covariances are known and stable. Even within the simplifying assumptions of the model (Gaussian returns and signals, weak predictability), an allocation built on it can fail for three distinct reasons:
\begin{itemize}
\item \emph{Estimation:} the covariances and the cross-covariance come from finite samples, and the canonical directions and spectrum are obtained through a whitening that is itself noisy. 
\item \emph{Regime change:} our framework is stationary, and if the return covariance or the predictability changes materially, any allocation calibrated on the past fails, isotropic or not. This is a general problem that is out of the scope of this paper. 

\item \emph{Isotropy:} even with exact parameters and a stable regime, not every canonical mode deserves capital, and spreading risk evenly across modes with negligible predictability is dilutive.
\end{itemize}
The first and the third are the subject of ongoing work: what an estimated whitening does to the risk of an allocation, what a sample can tell about the canonical frame and spectrum, and how the allocations compare once the covariances and the predictability are estimated. In this paper the three matrices are taken as known: the results are statements about the population, and none is a claim of out-of-sample performance.

The paper follows this order: \cref{sec:stage} sets up the geometry, \cref{sec:allocations} describes the allocations in it and follows them on a worked example, and \cref{sec:conclusion} concludes. Proofs are in the appendix.

\newpage
\section{The geometry of signal-driven portfolios}\label{sec:stage}

This section sets up the geometry in three steps. In risk-adjusted coordinates, every signal-linear allocation is a matrix $T$ whose length is its risk and whose alignment with the normalized predictability $\Pit$ is its expected return (\S\ref{Sec:SignalLinear}). These coordinates make risk transparent: how an allocation spreads it is given by $T$ alone, its distortion is measured by its anisotropy, and the distortion-free allocations, the isotropic ones, are the scaled identities in some frame (\S\ref{sec:isotropy}). Return, by contrast, depends on one frame only: the canonical frame of $\Pit$, intrinsic and unique, in which only the diagonal of an allocation contributes to the expected return (\S\ref{Sec:CanonicalCoordinates}).

\subsection{The space of signal-linear allocations}
\label{Sec:SignalLinear}

We work in an idealized framework. We consider $n$ assets with returns $r\in\R^n$ and $m\ge n$ predictive signals $s\in\R^m$, both centered and jointly Gaussian (assumption G), with $\Om=\E[rr^\top]\succ0$, $\Xib=\E[ss^\top]\succ0$, and cross-covariance $\Pi=\E[rs^\top]$. Throughout we take these matrices as known and well-estimated (assumption P), and locate the uncertainty in the \emph{realization} of the signal $s$, a noisy or biased signal, the error channel the compounding chain amplifies. %

\begin{minipage}{\columnwidth}
\vspace{0.5cm}
\begin{center}
\begin{tikzpicture}
    \node[draw, circle, minimum size=3em] (signals) at (0,0) {$\begin{array}{c} {s} \in \mathbb{R}^m \\ {\Xi}=\E[{s}{s}^\top ] \end{array}$};%
    \node[above=0.5em of signals] {Signals};
    \node[draw, circle, minimum size=3em] (assets) at (6,0) {$\begin{array}{c} {r} \in \mathbb{R}^n \\ {\Omega}=\E[{r}{r}^\top ] \end{array}$};
    \node[above=0.5em of assets] {Returns};
    \draw[-Stealth, thick] (signals) -- (assets) node[midway, below] {${w} = {L}^\top {s}$} node[midway, above] {Trading};
			
    \draw[Stealth-Stealth, thick] (signals.north east) 
        to[out=25, in=155] node[below=0.1cm] {$\Pi=\E[{r}{s}^\top ]$} node[above=0.cm] {Predictability} (assets.north west);
\end{tikzpicture}
\end{center}
\vspace{0.5cm}
\end{minipage}

A signal-linear strategy is any allocation $w=L^\top s$ with $L\in\R^{m\times n}$ fixed and constant through time. Under the Gaussian assumption, the
expected PnL and portfolio variance are:
\begin{equation}\label{eq:functionals}
\E[w^\top r]=\Tr(L\Pi),\qquad \Var[w^\top r]\approx\Tr(\Xib L\Om L^\top).
\end{equation}
The approximation drops a $\Tr(\Pi L \Pi L)$ term containing squared cross-correlations, controlled by the squared canonical correlations and negligible in the weak-predictability regime (assumption W; see \cref{App:Variance}). These are the expressions of~\cite[Proposition~1]{FTZ}, who make the same approximation.%

From \eqref{eq:functionals}, the standard Mean-Variance solution is easily computed; maximizing expected PnL minus $\frac{\gamma}{2}$ times variance yields:
\begin{equation}
  L^\top_{\mathrm{MV}} = \frac{1}{\gamma}\, \Omega^{-1}\Pi\,\Xi^{-1},
  \qquad  w_{\mathrm{MV}} = \frac{1}{\gamma}\,   \Omega^{-1}\Pi\,\Xi^{-1}s.
  \label{eq:MV}
\end{equation}
This is equivalent to regressing returns on signals (computing the conditional mean $\E[r|s] = \Pi\Xi^{-1}s$) and then applying the
decorrelation operator $\Omega^{-1}$. The risk-aversion parameter $\gamma$ is calibrated to a target volatility $\sigma$, with $\sigma^2 = \Var[w^\top r]$. 

Now, working directly with $L$ (defined in natural coordinates) is awkward, because $L$ entangles everything (e.g. signal aggregation, portfolio construction, risk minimization, leverage). This is clearly visible in the variance of the strategy, which is a function of the operator $L$ and the two covariances $\Om$ and $\Xib$.  Two frameworks can differ in $L$ for unrelated reasons and the matrix does not say which. 

A change of variables clarifies this. %
We define the whitened operator $T\in\R^{n\times m}$ by the exact, invertible change of variables\footnote{This change of variables appears in the Internet Appendix of~\cite{KMP} (Section~I.C), where it is used once, to recover the Mean-Variance solution as their problem under a Frobenius norm.}:
\begin{equation}\label{eq:cov}
T=\tfrac{\sqrt n}{\sigma}\,\Om^{\half}L^\top\Xib^{\half}\quad\Longleftrightarrow\quad
L^\top=\tfrac{\sigma}{\sqrt n}\,\Om^{\ihalf}T\,\Xib^{\ihalf}.
\end{equation}
A direct computation then recasts the functionals of \eqref{eq:functionals} as:
\begin{equation}\label{eq:scores}
\E[w^\top r]=\tfrac{\sigma}{\sqrt n}\,\langle T,\Pit\rangle_F,\qquad
\Var[w^\top r]\approx\tfrac{\sigma^2}{n}\,\|T\|_F^2,\qquad \Pit:=\Om^{\ihalf}\Pi\,\Xib^{\ihalf},
\end{equation}
where $\Pit$ is the normalized predictability matrix, the adjusted cross-covariance of~\cite{FTZ} and a central object of this paper, and $\langle A, B \rangle_F = \Tr(A B^\top)$ and $\|A\|_F=\Tr(A A^\top)^{1/2}$ are the Frobenius inner product and norm respectively. This is the metric used throughout the paper. It is not an additional assumption: in whitened coordinates it is the metric of the variance, and the main nearness result holds in every unitarily invariant norm (\cref{thm:IM}).

The case $m=n$ with one signal per asset, each meant to forecast the return of its own asset, appears repeatedly below. We call such a signal a \emph{predictor} and write it $p$, with covariance $\Xib_p=\Cov(p)$, cross-covariance $\Pi_p=\Cov(r,p)$ and normalized predictability $\Pit_p=\Om^{\ihalf}\Pi_p\,\Xib_p^{\ihalf}$. Results stated with $s$ hold for every $m\ge n$, and those stated with $p$ are for this case.

In whitened coordinates, the two covariances are absorbed symmetrically into the metric. %
The corresponding bases, referred to as reference bases, are defined by $\{\Om^{\ihalf}e_i\}$ and $\{\Xib^{\ihalf}e_j\}$, where $\{e_i\}$ and $\{e_j\}$ are the natural return and signal bases. They form a set of respectively $n$ and $m$ uncorrelated, unit-risk portfolios and signal combinations, with no privileged direction.

But those are not the only ones. %
Rotating them, by any orthogonal $B\in O(n)$ on the return side and $U\in O(m)$ on the signal side, with $O(k)$ the group of $k\times k$ orthogonal matrices, yields another set of uncorrelated, unit-risk directions, $\{\Om^{\ihalf}Be_i\}$ and $\{\Xib^{\ihalf}Ue_j\}$, and every such set arises this way. 
We call such a pair of bases a \emph{frame}, with coordinates $(B,U)$ relative to the reference whitening, and $B^\top T\,U$ the \emph{coefficient matrix} of $T$ in it; choosing a whitening amounts to choosing a frame\footnote{
Any map $r\mapsto Ar$ with $\E[(Ar)(Ar)^\top]=I$ has $A=B^\top\Om^{\ihalf}$ for some orthogonal $B$, and likewise for signals.
In the language of physics, this choice is a gauge: changing the reference whitening by $(R_B,R_U)$ changes the coordinates of every allocation, $T\mapsto R_BTR_U^\top$ and $\Pit\mapsto R_B\Pit R_U^\top$, but does not change the allocation. Risk, return and the singular values of $T$ are gauge invariant.
}. 

We say that $T$ is \emph{diagonal} in $(B,U)$ when its coefficient matrix vanishes off the leading diagonal, i.e. $\forall i \neq j,\ B_i^\top T\,U_j=0$, and a \emph{scaled identity} in $(B,U)$ when it equals $c\,[I_n\mid 0]$. Clearly, any allocation $T$ is diagonal in its \emph{own frame} $(B_T, U_T)$, as defined by the singular value decomposition (SVD) $T=B_T\Sigma_T U_T^\top$, with its singular values $\sigma_k(T)$ as coefficients.

The reference frame $(I_n,I_m)$, in which $T$ is its own coefficient matrix, has a special status among all frames: $\{\Om^{\ihalf}e_i\}$ is the risk-orthonormal basis closest (for a large set of distances\footnote{
For any real $q$, $\|\Om^{q}(\Om^{\ihalf}B-I)\|_F^2=\Tr\Om^{2q-1}+\Tr\Om^{2q}-2\Tr(\Om^{2q-\half}B)$, minimized over $B\in O(n)$ at $B=I_n$ since $\Tr(SB)\le\Tr S$ for $S\succeq0$. 
This covers the Mahalanobis distance of~\cite{Benichou} ($q=0$, the Frobenius distance between the two bases) and the tracking-error distance of the minimum-torsion bets of~\cite{Meucci2015} ($q=\half$), whose solution at fixed volatilities is the same whitening.
}~\cite{Benichou, BasisImmunity}) to the natural asset basis $\{e_i\}$, and likewise on the signal side. 

The same pair of rotations describes a redefinition of the assets and signals.

\begin{lemma}[Redefinition of the assets and signals]\label{lem:redef}
Under an invertible linear redefinition $r'=Gr$, $s'=Js$ of the assets and signals, $\Om'=G\Om G^\top$, $\Xib'=J\Xib J^\top$ and $\Pi'=G\Pi J^\top$. The same strategy is then represented by $T'=R_B\,T\,R_U^\top$ and the predictability by $\Pit'=R_B\,\Pit\,R_U^\top$, with $R_B=\Om'^{\ihalf}G\,\Om^{\half}$ and $R_U=\Xib'^{\ihalf}J\,\Xib^{\half}$ orthogonal.
\end{lemma}
The proof is in \cref{app:intrinsic}. We call \emph{intrinsic} a quantity or a construction that such a redefinition leaves unchanged: a function of $T$ and $\Pit$ that takes the same value on $T'$ and $\Pit'$, or a rule that builds a strategy from $\Om$, $\Xib$ and $\Pi$ and gives the same strategy when it is applied after the redefinition. Risk, return and the singular values of $T$ are intrinsic.

In any whitened coordinates, that is, in any frame:%
\begin{itemize}
\item \emph{Risk is squared length:} portfolio variance is (prop. to) the squared Frobenius norm of $T$;
\item \emph{Return is alignment:} expected PnL is (prop. to) the Frobenius inner product of $T$ with $\Pit$.
\end{itemize}
In this setting, the simplest strategy is to align fully with predictability: $T_{\mathrm{MV}} \propto \Pit$, which is exactly the Mean-Variance allocation \eqref{eq:MV} expressed in whitened coordinates. 

Whitened coordinates do more than simplify the formulas: this change of perspective makes risk \emph{transparent} and explicit, and performance visible. 
The risk is fully embedded in the operator $T$: how it is spread, both across return and signal directions, is given by $T$ alone, in its own frame (\cref{sec:isotropy}). The performance is then a property of the alignment of $T$ with $\Pit$, that is how much both frames overlap (\cref{Sec:CanonicalCoordinates}).

\subsection{Risk and isotropy}\label{sec:isotropy}

In whitened coordinates the operator of the chain \eqref{eq:mv-schematic} is $\Om^{\ihalf}\,\Pit\,\Xib^{\ihalf}$. The two outer factors are the change of variables \eqref{eq:cov}, common to every allocation, and the operator $T$ is the middle factor only, equal to $\Pit$ up to scale for Mean-Variance. The geometry of this paper describes that middle factor. The effect of the outer factors, once the whitening is estimated, is left to the ongoing work mentioned in the introduction.

The risk of the allocation is given directly by its singular values $\sigma_k(T)$, the diagonal $\Sigma_T$ in its own frame $(B_T, U_T)$.

Along unit return direction $u$, the portfolio's risk is $\tfrac{\sigma^2}{n}\,u^\top TT^\top u$, while a unit move of the whitened signal along direction $v$ adds risk $\tfrac{\sigma^2}{n}\,v^\top T^\top Tv$. The two maps $TT^\top$ and $T^\top T$ share their nonzero eigenvalues, the squared singular values of $T$, whose sum is the total variance $\tfrac{\sigma^2}{n}\|T\|_F^2$.

The singular pairs of $T$ link signal directions $\Xib^{\ihalf}U_Te_k$ to return directions $\Om^{\ihalf}B_Te_k$, and the gain $\sigma_k(T)$ fixes how much risk flows along each link. This part of the chain, in these coordinates, has become diagonal and explicit. The operator $\Sigma_T$ stretches some links relative to others, so an error entering along a high-gain signal direction is amplified, and risk piles up on the corresponding return direction. 

A natural measure of this distortion is the dispersion of the squared gains around their mean $\overline{\sigma^2}=\tfrac1n\Tr(TT^\top)$, the variance of the risk spectrum. 
\begin{equation}\label{eq:anisotropy}
\text{Anisotropy:} \qquad I(T)=\tfrac1n\bigl\|TT^\top-\overline{\sigma^2}\,I_n\bigr\|_F^2=\tfrac1n\sum_k\bigl(\sigma_k^2-\overline{\sigma^2}\bigr)^2.
\end{equation}
Like risk and return, the anisotropy $I$ is intrinsic (\cref{lem:redef}): it depends on the singular values of $T$ only, so it is unchanged by a change of frame and by any linear redefinition of the assets and signals.


The distortion-free allocations, $I(T)=0$, carry the same risk in every direction. We call them \emph{isotropic}. Unlike the diversification measures recalled in the introduction, which are defined relative to a chosen basis, isotropy is basis-free: it is the frame-independent form of diversification, favouring no uncorrelated direction, whichever directions one calls fundamental.

\begin{lemma}[Isotropic locus]\label{lem:isoloc}
The following are equivalent:
\begin{enumerate}
  \item $T$ is isotropic: $I(T)=0$, i.e.\ $TT^\top\propto I_n$;
  \item the spectrum of $T$ is flat: $\sigma_1(T)=\cdots=\sigma_n(T)$;
  \item $T$ is a scaled identity in some frame: $B^\top T\,U\propto[I_n\mid0]$ for some $(B,U)$, i.e.\ $T$ is proportional to a partial isometry $BU_{\to n}^\top$.
\end{enumerate}
\end{lemma}
\begin{proof}
(1)$\Leftrightarrow$(2) since the eigenvalues of $TT^\top$ are the $\sigma_k(T)^2$; (2)$\Leftrightarrow$(3) since $T$ is diagonal in its own frame, with its singular values as coefficients.
\end{proof}

Isotropy as defined is first a return-side condition. However, when $m=n$, we also have $T^\top T \propto I_n$ and the allocation is distortion-free in both spaces. For $m>n$, $T^\top T \propto U_{T,\to n}U_{T,\to n}^\top$, the orthogonal projector onto the $n$ signal directions the allocation uses: it is distortion-free on those and ignores the remaining $m-n$ directions.

Isotropy also limits how far a signal error can be amplified. An error $\delta\tilde s$ in the whitened signal moves the whitened position by $\tfrac{\sigma}{\sqrt n}\,T\delta\tilde s$. Among errors of a given size, the largest move is along the first singular direction of $T$, with gain $\|T\|_{\mathrm{op}}=\sigma_1(T)$. The size of an error is that of the whitened error, $\|\delta\tilde s\|^2=\delta s^\top\Xib^{-1}\delta s$, a Mahalanobis distance that does not depend on how the signals are defined. The amplification measured this way is that of the operator $T$ alone: the two whitenings $\Om^{\ihalf}$ and $\Xib^{\ihalf}$ are common to every allocation, isotropic or not, and an error that is large in this metric, for instance one along a direction of small signal variance, is not reduced by isotropy. 

At fixed risk, we measure the largest gain by the \emph{amplification}:
\begin{equation}\label{eq:amplification}
A(T)=\frac{\sigma_1(T)}{\bigl(\overline{\sigma^2}\bigr)^{1/2}}=\frac{\sqrt n\,\|T\|_{\mathrm{op}}}{\|T\|_F}\in[1,\sqrt n],
\end{equation}
which is $1$ when risk is spread evenly and $\sqrt n$ when it sits on a single direction. %
$I(T)$ is an average measure of distortion and $A(T)$ a worst-case one.
Isotropy minimizes amplification: $A(T)\ge1$ with equality if and only if $T$ is isotropic.

Both measures are functions of the risk shares $p_k=\sigma_k^2/\sum_j\sigma_j^2$ of the $n$ singular directions, and both belong to one family. The \emph{effective number of bets} of order $\alpha\ge0$ is the Hill number
\begin{equation}\label{eq:hill}
N_\alpha(T)=\Bigl(\sum_k p_k^\alpha\Bigr)^{1/(1-\alpha)}\in[1,n],\qquad N_1(T)=\exp\Bigl(-\sum_k p_k\ln p_k\Bigr),\qquad N_\infty(T)=\frac1{\max_k p_k},
\end{equation}
the last two by continuity. Each $N_\alpha$ is intrinsic for the same reason as $I$, and equals $n$ exactly at isotropy. The anisotropy and the amplification are its orders $2$ and $\infty$,
\begin{equation}\label{eq:hill-IA}
\frac{I(T)}{\bigl(\overline{\sigma^2}\bigr)^2}=\frac{n}{N_2(T)}-1,\qquad A(T)^2=\frac{n}{N_\infty(T)},
\end{equation}
and the entropy-based effective number of bets of Meucci~\cite{Meucci2009} is the order $1$. The family is that of Hill~\cite{Hill1973}, noted for portfolios in~\cite{Meucci2015}.

The intrinsic $N_\alpha(T)$ also addresses the basis-dependence recalled in the introduction. In any orthonormal basis $B$ of the whitened return space, the risk shares of the allocation are the normalized diagonal of $B^\top TT^\top B$, and the effective number of bets computed from them is at least $N_\alpha(T)$, with equality in the frame of $T$ itself (\cref{app:hill-min}). 

The intrinsic number is thus the smallest over all bases, and an isotropic allocation carries $n$ bets in every basis. 
This holds for every signal-linear allocation $T$, and it is informative because $TT^\top$, the covariance of the whitened positions over the signal realizations, has rank up to $n$. A single portfolio, the object of~\cite{Meucci2009,Meucci2015}, has a risk matrix of rank one: its intrinsic number of bets is always one, and for it a basis must be chosen.

Finally, all isotropic allocations of a given scale are indistinguishable by risk: they share the same flat spectrum, hence the same variance, anisotropy and amplification. What distinguishes them is $T$ itself: which return direction is paired with which signal direction. On that last point specifically, this pairing is not tied to a single frame: for \emph{any} return basis $B$, taking the first $n$ signal directions to be $T^\top B$ makes $T$ proportional to the identity in that frame\footnote{
\label{fn:orbit}
Rotating both halves of a frame by the same $R\in O(n)$, and the trailing $m-n$ signal directions by any $R'\in O(m-n)$, $(B,U)\mapsto(BR,\,U\operatorname{diag}(R,R'))$, maps the coefficient matrix $C=B^\top TU$ to $R^\top C\operatorname{diag}(R,R')$. The rotations that leave $C$ unchanged form the stabilizer of the allocation: only sign flips and rotations within degenerate singular subspaces for a generic $T$, all of $O(n)$ for $[I_n\mid0]$. A generic allocation has essentially one own frame; an isotropic one is the identity along a whole orbit of them.
}.  

An isotropic allocation is thus a pairing of return and signal directions rather than a pair of bases. Two such pairings differ by a rotation: for $m=n$ the isotropic allocations of unit scale are the orthogonal matrices, $\|T-T'\|_F^2=2\bigl(n-\Tr(T^\top T')\bigr)$ measures by how much one rotates the signal directions relative to the other, and the distance to the reference allocation $T=I_n$ is $8\sum_k\sin^2(\varphi_k/2)$, with $\varphi_k$ the rotation angles of $T$, one per invariant plane. Which pairing to use is a choice the risk geometry cannot make: it needs a criterion from outside risk, which the canonical frame of $\Pit$ provides.

\subsection{The canonical frame}\label{sec:canonical}
\label{Sec:CanonicalCoordinates}

The whole geometry turns on $\Pit$, so it is not surprising that its own frame, called the canonical frame, occupies a central place. Unlike the reference frame $(I_n, I_m)$, the frame of $\Pit$ is \emph{intrinsic}: mapped back to the assets and signals, it is the same under any linear redefinition of them, and it does not depend on any particular allocation $T$ (\cref{lem:intrinsic}).

Write the singular value decomposition:
\begin{equation}\label{eq:svd}
\Pit=\Bt\,\Pst\,\Ut^\top,\qquad \Pst=[\operatorname{diag}(\psit_1,\dots,\psit_n)\mid 0],\quad
\psit_1\ge\cdots\ge\psit_n\ge0,
\end{equation}
with $\Bt\in\R^{n\times n}$, $\Ut\in\R^{m\times m}$ orthogonal and $\Ut_{\to n}$ its first $n$ right singular vectors. The singular values $\psit_k$ are the canonical correlations between returns and signals, and the associated rank-one allocations:
\begin{equation}\label{eq:canport}
\wt w_k=\Om^{\ihalf}\Bt_k\,\Ut_k^\top\Xib^{\ihalf}s
\end{equation}
are the \emph{canonical portfolios} of Firoozye, Tan and Zohren~\cite{FTZ}: the uncorrelated, unit-variance directions along which returns are predictable, ranked by how predictable they are.

\begin{lemma}[The canonical frame is intrinsic]\label{lem:intrinsic}
The canonical frame, the portfolios $\{\Om^{\ihalf}\Bt_i\}$ and signal combinations $\{\Xib^{\ihalf}\Ut_j\}$, is unique up to a joint sign flip of each pair $k$ and rotations within degenerate singular subspaces of $\Pit$ (including its kernel). Together with the canonical correlations $\psit_k$, it is intrinsic in the sense of \cref{lem:redef}. The reference frame $(I_n,I_m)$ is not: the portfolios $\Om'^{\ihalf}e_i$ built after the redefinition are, in the original assets, $\Om^{\ihalf}R_B^\top e_i$.
\end{lemma}
The invariance of the canonical frame is a classical property of canonical correlation analysis~\cite{Hotelling}; the contrast with the reference frame is what matters here. A proof of both is given in \cref{app:intrinsic}.

In the canonical frame $(\Bt,\Ut)$, diagonality has a direct economic meaning. Write $\Tt=\Bt^\top T\,\Ut$ for the coefficient matrix, so that $T=\sum_{ij}\Tt_{ij}\,\Bt_i\Ut_j^\top$, with $\Tt$ full in general. The two scores of \eqref{eq:scores} then become
\begin{equation}\label{eq:earncost}
\langle T,\Pit\rangle_F=\sum_i \Tt_{ii}\,\psit_i,\qquad \|T\|_F^2=\sum_{ij}\Tt_{ij}^2 .
\end{equation}
Expected return depends on the diagonal entries of $\Tt$ only, whereas the variance is the sum of all squared entries: an off-diagonal entry adds to the risk without contributing to the return. This is the reason the optimal allocations will decompose along the canonical portfolios $\wt w_k$ (\cref{thm:irmv}).

The ratio of the two scores is the Sharpe ratio of the allocation:
\begin{equation}\label{eq:sharpe}
S(T)=\frac{\langle T,\Pit\rangle_F}{\|T\|_F}=\frac{\sum_i\Tt_{ii}\,\psit_i}{\|\Tt\|_F},
\end{equation}
which depends on $T$ only through its direction and is at most $\|\Pit\|_F=\|\psit\|_2$ by Cauchy--Schwarz.

We call $T$ \emph{aligned} with $\Pit$ when its own frame is the canonical frame, i.e.\ when $\Tt$ is diagonal (up to rotations within degenerate singular subspaces of $\Pit$); the risk is then $\sum_i\Tt_{ii}^2$, carried by the canonical pairs only, and the $|\Tt_{ii}|$ are the singular values of $T$.

The canonical frame determines the return; isotropy concerns the distribution of risk. The two are independent: alignment is a property of the frame of an allocation, isotropy of its singular values, and an allocation can have either without the other. This is the topic of \cref{sec:allocations}.

\newpage
\section{Allocations in whitened coordinates}\label{sec:allocations}

Having defined the geometry of signal-driven allocations and identified the canonical frame $(\Bt, \Ut)$ as the privileged one, we are now ready to analyze several common signal-driven allocation profiles.
The whitened coordinates simplify the comparison: each allocation is a frame together with the weights it places in that frame, and approaches that were derived from different arguments and appear unrelated can be compared on these two features.


Throughout, allocations are compared in whitened coordinates at a common risk budget $\sigma$, to leading order in the weak-predictability regime (\cref{App:Variance}), and scored in population.

\subsection{Mean-Variance}\label{sec:MV}

Mean-Variance, the simplest approach, serves as a benchmark. Maximizing expected return at fixed risk $\sigma$ is achieved through $T_{\mathrm{MV}}\propto\Pit$: the Mean-Variance frame is the canonical frame, with spectrum proportional to $(\psit_k)$. Saturating the variance constraint, it takes the following form:
\begin{equation}\label{eq:Allocation-MV}
T_{\mathrm{MV}} = \frac{\sqrt{n}}{\|\Pit\|_F}\Pit=\sum_k \frac{\psit_k}{(\frac1n\sum_k\psit_k^2)^{1/2}}\,\Bt_k\Ut_k^\top, \qquad w_{\mathrm{MV}} = \sigma\sum_k \frac{\psit_k}{(\sum_k\psit_k^2)^{1/2}}\, \wt w_k
\end{equation}
The Mean-Variance portfolio decomposes along the canonical portfolios \eqref{eq:canport},  weighting each mode by its canonical correlation~\cite{FTZ}. Its squared Sharpe ratio is the largest attainable, by \eqref{eq:sharpe}:
\begin{equation}\label{eq:SR-MV}
S^2_{\mathrm{MV}}=\sum_k\psit_k^2.
\end{equation}
Each canonical mode $k$ carries a risk share $p_k=\psit_k^2/\sum_i\psit_i^2$, so a steep spectrum puts most of the risk on a handful of canonical portfolios. 

The amplification $A(T_{\mathrm{MV}})$ grows with the steepness, while the anisotropy decreases with $\mathrm{PR}=1/\sum_k p_k^2=N_2(T_{\mathrm{MV}})$, the participation ratio of the risk shares, the effective number of canonical portfolios carrying risk:
\begin{equation}\label{eq:ParticipationRatio}
A(T_{\mathrm{MV}})=\frac{\sqrt n\,\psit_1}{(\sum_k\psit_k^2)^{1/2}},\qquad
I(T_{\mathrm{MV}})=\frac{n}{\mathrm{PR}}-1,\qquad
\mathrm{PR}=\frac{(\sum_k\psit_k^2)^2}{\sum_k\psit_k^4}\in[1,n].
\end{equation}
This is the middle factor of the chain \eqref{eq:mv-schematic} expressed in the canonical frame: the more anisotropic the predictability, the more anisotropic the allocation, and the more a signal error along the leading modes is magnified.

\subsection{Isotropic allocations}\label{sec:IsotropicApps}

At the other extreme are isotropic allocations that spread risk evenly across all directions, privileging none. Those are indistinguishable by risk (\cref{sec:isotropy}) and differ only in how they align with the canonical frame. We know by \eqref{eq:cov} that every signal-linear allocation is of the form:
\begin{equation}\label{eq:iso-shape}
w\propto\Om^{\ihalf}\,T\,\Xib^{\ihalf}s,
\end{equation}
and by \cref{lem:isoloc} it is isotropic exactly when the middle factor is proportional to a partial isometry, that is when $TT^\top \propto I_n$: the whitening fixes the metric on each side and the operator $T$ pairs the return and signal directions.

\subsubsection{ERP and the Geometric Mean: isotropy without the predictability}\label{sec:ERP}

Eigenrisk Parity (\emph{ERP}), introduced by Benichou et al.~\cite{Benichou}, was the first systematic approach to exploit isotropy for portfolio construction. The original derivation combines a symmetry argument with a proximity argument (a Mahalanobis distance) to determine the two whitenings. 

Let $p$ be a predictor (\cref{Sec:SignalLinear}). Where a standard Mean-Variance allocation implicitly treats $p$ as the conditional mean $\E[r|p]$:
\begin{equation}
w_{\mathrm{MV}} \propto \Om^{-1} p,
\label{eq:MV-Benichou}
\end{equation}
\cite{Benichou} anchors on the reference frame, the two natural whitened bases (\cref{Sec:SignalLinear}), and, by symmetry, invests in each whitened asset in proportion to its whitened predictor \cite[Eq.~(8)]{Benichou}:
\begin{equation}
w_{\mathrm{ERP}} \propto \Om^{-1/2}\Xib_p^{-1/2}p.
\label{eq:ERP}
\end{equation}
Using $p$ as the signal, \eqref{eq:ERP} is \eqref{eq:iso-shape} with $T_{\mathrm{ERP}}=I$: ERP is the identity in the reference frame, fixed with no reference to the predictability.

From a proximity standpoint, Segonne~\cite[\S1.5.2]{QuantBasics101} shows that isotropic allocations strictly closer to the Mean-Variance allocation \eqref{eq:MV-Benichou} exist, also a function of $\Om$ and $\Xib_p$ alone. For instance, working directly in the whitened return basis $\Om^{-1/2} e_i$, with signal $p' = \Om^{-1/2} p$ and covariance $\Xib_p' = \Om^{-1/2}\Xib_p \Om^{-1/2}$, the nearest allocation then takes the form:
\begin{equation}
  w_{\mathrm{GM}} \propto \Om^{-1/2} {\Xib_p'}^{-1/2} p'= \Om^{-1/2} \big(\Om^{-1/2}\Xib_p\,\Om^{-1/2}\big)^{-1/2} \Om^{-1/2} p = \big(\Om^{-1}\,\#\,\Xib_p^{-1}\big)\,p,
  \label{eq:GM}
\end{equation}
where $A\#B = A^{\half}(A^{\ihalf}BA^{\ihalf})^{\half}A^{\half}$ is the matrix geometric mean (GM). It is \eqref{eq:iso-shape} with $T_{\mathrm{GM}} = \big(\Om^{-1/2}\Xib_p\,\Om^{-1/2}\big)^{-1/2} \Om^{-1/2} \Xib_p^{1/2}$. The GM frame, given by the SVD of $\Om^{\ihalf}\Xib_p^{\half}$\footnote{
Write $\Om^{\ihalf}\Xib_p^{\half}=B_p\Sigma_pU_p^\top$ for its singular value decomposition. Then $\Om^{\ihalf}\Xib_p\Om^{\ihalf}=B_p\Sigma_p^2B_p^\top$ and $T_{\mathrm{GM}}=B_p\Sigma_p^{-1}B_p^\top\,B_p\Sigma_pU_p^\top=B_pU_p^\top$: an orthogonal matrix, the identity in the frame $(B_p,U_p)$. The Geometric-Mean allocation is therefore isotropic, and its frame is the singular frame of $\Om^{\ihalf}\Xib_p^{\half}$, the return portfolios $\Om^{\ihalf}B_pe_k$ paired with the predictor combinations $\Xib_p^{\ihalf}U_pe_k$, where ERP is the identity in the reference frame $(I_n,I_n)$. The two frames coincide, $B_p=U_p$, exactly when $\Om^{\ihalf}\Xib_p^{\half}$ is symmetric, i.e.\ when $\Om$ and $\Xib_p$ commute.
}, is of the form $(T_{\mathrm{GM}}B,\,B)$ for any $B\in O(n)$ (\cref{fn:orbit}).

From there, two observations follow:
\begin{itemize}

\item First, the two constructions use the same distance. The Mahalanobis distance of~\cite{Benichou} is a Frobenius distance between bases, which~\cite{Benichou} apply in the natural basis of the returns and in that of the predictor, separately. Applied once, to the predictor expressed in whitened return coordinates or to the returns expressed in whitened predictor coordinates, the same distance selects the Geometric Mean, and in the second case it is exactly the Frobenius distance $\|T-\Om^{\ihalf}\Xib_p^{\half}\|_F$ to the Mean-Variance operator of \eqref{eq:MV-Benichou} (\cref{lem:proximity}). 

The Geometric Mean is thus the isotropic allocation nearest to the Mean-Variance allocation \eqref{eq:MV-Benichou}. ERP instead keeps each whitened variable nearest to its natural counterpart, and is never closer to \eqref{eq:MV-Benichou} than the Geometric Mean. The two coincide exactly when $\Om$ and $\Xib_p$ commute, for then the polar factor of $\Om^{\ihalf}\Xib_p^{\half}$ is the identity. 
Besides, they remain close when the two covariances are close to commuting, as for predictors built from the returns themselves (\cref{sec:example}), and they stay highly correlated even in adversarial cases\footnote{
\label{fn:angle}
To the order of \eqref{eq:scores}, the correlation between the returns of two isotropic allocations $T$ and $T'$ at the same risk is $\langle T,T'\rangle_F/n=1-\|T-T'\|_F^2/(2n)$. In the three-asset case of~\cite[\S3.1.3]{BasisImmunity}, with returns correlated at $\rho$ on one pair and predictors at $-\rho$ on an overlapping pair, the correlation between the Geometric-Mean allocation and ERP is $0.98$ at $\rho=0.9$ and stays above $0.88$ as $\rho\to1$. In dimension two, with both covariances of condition number $10^4$ and principal axes $\pi/8$ apart, it falls to $0.43$.
}. They can differ substantially when both covariances are ill-conditioned with different principal axes.

\item Second, ERP, defined as $T_{\mathrm{ERP}}=I$ in the reference coordinates, is not intrinsic: its symmetric square roots follow a rotation of the assets but do not transform under a general change of asset basis, so in another asset basis $T=I$ would be a different strategy. Rescaling the assets individually, normalizing each by its volatility for instance, is already such a change, a dependence noted in~\cite{Benichou}, who fix the basis by working with returns and predictors of unit variance. 

On the other hand, the Geometric-Mean (GM) allocation does not depend on the basis: it is congruence-covariant, i.e.\ $(AXA^\top)\#(AYA^\top)=A(X\#Y)A^\top$, so \eqref{eq:GM} transforms with any invertible redefinition of the assets, the predictor being redefined with them, and is the same strategy in every asset basis (\cref{app:intrinsic}).

More to the point, the Geometric-Mean allocation is ERP computed in a basis where $\Om$ and $\Xib_p$ commute, for instance one that diagonalizes both\footnote{
Such a basis always exists: with $V$ the eigenvectors of $\Om^{\ihalf}\Xib_p\Om^{\ihalf}$, $A=V^\top\Om^{\ihalf}$ gives $A\Om A^\top=I_n$ and $A\Xib_pA^\top$ diagonal. It is a change of basis by congruence, not a rotation; an orthogonal one exists only when $\Om$ and $\Xib_p$ commute.
}: there the two whitenings are compatible and $T=I$ is the polar factor\footnote{
\label{fn:polarfactor}
Every square matrix $M$ admits a polar decomposition $M=WH$, with $W$ orthogonal and $H=(M^\top M)^{\half}$ symmetric positive semidefinite~\cite{Higham}. In terms of a singular value decomposition $M=U\Sigma V^\top$, $W=UV^\top$ and $H=V\Sigma V^\top$: $H$ is unique, and $W$, the polar factor, is unique when $M$ is invertible.
} of $\Om^{\ihalf}\Xib_p^{\half}$; congruence-covariance then carries the strategy to every other basis. It is, in this sense, the intrinsic version of ERP.

\end{itemize}

\subsubsection{Agnostic Risk Parity: ERP on signals left unwhitened}\label{sec:ARP}

The isotropic allocations above require the covariance $\Xib_p$ of the predictor. \cite{Benichou} argue that it is the least reliable of the inputs: directional predictions are much more uncertain than risk predictions, and it is wiser not to rely on any particular correlation structure between them. Principal Portfolios leave the covariance of the signals aside to avoid estimating and inverting it (\cref{sec:PP}). The most agnostic choice is then $\Xib_p\propto I_n$, signals that are uncorrelated and of equal variance, which gives Agnostic Risk Parity (ARP)~\cite[Eq.~(11)]{Benichou}:
\begin{equation}\label{eq:ARP}
w_{\mathrm{ARP}}\propto\Om^{\ihalf}p .
\end{equation}
It is ERP computed under that hypothesis: it whitens the returns and uses the predictor as given. \cite{Benichou} also consider the family $\Xib_p\propto\varphi\,\Om+(1-\varphi)I_n$. ERP computed under it is ARP at $\varphi=0$, and at $\varphi=1$ it is $\Om^{\ihalf}\Om^{\ihalf}p=\Om^{-1}p$, which coincides with the Mean-Variance allocation \eqref{eq:MV-Benichou}. Under this form the two covariances commute, and ERP is the Geometric Mean.

ARP is not an isotropic allocation in general. The hypothesis is strong, and when it fails the allocation is isotropic only in the coordinates where it was assumed to be. In natural coordinates it leaves out the outer factor $\Xib_p^{\ihalf}$ of \eqref{eq:iso-shape}. In the true whitened coordinates it is $T_{\mathrm{ARP}}=\Xib_p^{\half}$, symmetric positive definite: its polar factor is the identity, as for ERP, and its spectrum is that of $\Xib_p^{\half}$ rather than flat, so that it spreads its risk according to the covariance of the signals. That covariance contains no information on predictability in general. For moving averages of the returns it does (\cref{sec:ma}). \Cref{sec:two-budgets} uses Agnostic Risk Parity as an anchor.

\subsubsection{The Isotropic-Mean: isotropy in the canonical frame}\label{sec:IM}

The constructions of \cref{sec:ERP,sec:ARP} are functions of $\Om$ and $\Xib_p$ alone, with no reference to the predictability $\Pit$. Among all isotropic allocations, that is among all scaled partial isometries of \cref{lem:isoloc}, the one maximizing the alignment $\Tr(T^\top\Pit)$, i.e.\ by \eqref{eq:sharpe} the Sharpe ratio, is the Isotropic-Mean (initially proposed in~\cite{BasisImmunity}). By the \emph{von Neumann trace inequality}~\cite{vonNeumann}, $\Tr(T^\top\Pit)$ is maximized exactly when $T$ shares the singular vectors of $\Pit$ (\cref{app:IM}). It is a scaled identity in the canonical frame with the following properties:

\begin{theorem}[Isotropic-Mean: three lenses]\label{thm:IM}
Assume $\psit_n>0$. The allocation
\[
\Tt_{\mathrm{IM}} \propto [I_n\mid0] \qquad w_{\mathrm{IM}}\propto\Om^{\ihalf}\Bt\,\Ut_{\to n}^\top\Xib^{\ihalf}s
\]
is, equivalently:
\begin{enumerate}[label=(\roman*),leftmargin=2.2em,itemsep=1pt]
\item the \emph{nearest partial isometry} to $\Pit$,  the polar factor of $\Pit$ (\cref{fn:polarfactor}), defined as:
\[
\polar(\Pit)=\Bt\Ut_{\to n}^\top=(\Pit\Pit^\top)^{\ihalf}\Pit,
\]
minimizing $\|\cdot-\Pit\|$ in every unitarily invariant norm (in particular the whitened-Frobenius / Mahalanobis norm);
\item the \emph{matrix geometric mean} of the inverse covariances, acting on the predictor $z=\Pi\Xib^{-1}s$ with covariance $\Gamma=\Cov(z)=\Pi\Xib^{-1}\Pi^\top$ (a predictor whose general role is discussed in \cref{sec:reconcile}):
\begin{equation}\label{eq:IM-v2}
w_{\mathrm{IM}}\propto(\Om^{-1}\#\Gamma^{-1})\,z;
\end{equation}
\item the allocation weighting all $n$ canonical portfolios \emph{equally}:
\[
w_{\mathrm{IM}}\propto\sum_k\wt w_k.
\]
\end{enumerate}
\end{theorem}

The proof is in \cref{app:IM}. The three lenses of \cref{thm:IM} provide three different perspectives:
\begin{enumerate}[label=(\roman*)]
\item establishes optimality in the variance metric, i.e. the Frobenius norm in whitened coordinates, which, for the predictor $z$ of (ii), is the Mahalanobis distance of~\cite{Benichou} applied in whitened coordinates (\cref{lem:proximity}), and, as a robustness bonus, in \emph{every} unitarily invariant norm at once: spectral, nuclear, every Schatten-$p$ and Ky-Fan norm.
\item is the symmetric view: with $A\#B$ the order-independent combination of two positive-definite matrices, $w_{\mathrm{IM}}$ is Mean-Variance with the return covariance $\Om$ replaced by its geometric mean with the forecast covariance $\Gamma$. 

The predictability $\Pi$ enters only through the conditional mean $z$ and its covariance: in whitened return coordinates, $\Om^{\ihalf}z=\Pit\,\Xib^{\ihalf}s=\sum_k\psit_k\,\Bt_k\,\Ut_k^\top\Xib^{\ihalf}s$, with covariance $\Om^{\ihalf}\Gamma\,\Om^{\ihalf}=\Pit\Pit^\top=\sum_k\psit_k^2\,\Bt_k\Bt_k^\top$. Its covariance $\Gamma$ thus contains the canonical return portfolios and the canonical spectrum, and the canonical signals $\Ut_k^\top\Xib^{\ihalf}s$ enter only through the value of $z$.
\item is the eigenrisk interpretation: the Isotropic-Mean places equal risk on each canonical mode, and this equal weighting follows from isotropy and best alignment without being assumed.
\end{enumerate}

As the polar factor of the (generally rectangular) $\Pit$, the Isotropic-Mean is well defined for every $m\ge n$. It is also intrinsic, as the Geometric-Mean allocation of \cref{sec:ERP} and as the polar factor of $\Pit$: the same strategy in every asset basis (\cref{lem:intrinsic}).

The squared Sharpe ratio of the Isotropic-Mean is:
\begin{equation}\label{eq:IM-Shp}
S^2_{\mathrm{IM}}=(\sum_k\psit_k)^2/n, 
\end{equation}
against Mean-Variance's \eqref{eq:SR-MV}. Their difference is exactly the dispersion of the canonical spectrum,
\[
S^2_{\mathrm{MV}}-S^2_{\mathrm{IM}}=\sum_k\Big(\psit_k-\tfrac1n\textstyle\sum_i\psit_i\Big)^2=n\,\Var(\psit),
\]
so the Isotropic-Mean gives up precisely the \emph{spread} of predictability that Mean-Variance concentrates on, and the two coincide only when the spectrum is flat. The sacrifice is smallest when predictability is evenly spread and largest when it is concentrated in a few modes:
\[
\frac{S^2_{\mathrm{IM}}}{S^2_{\mathrm{MV}}}=\frac{(\sum_k\psit_k)^2}{n\sum_k\psit_k^2}\in\big[\tfrac1n,1\big].
\]
In exchange, its amplification is $1$ and its anisotropy $0$: every canonical portfolio carries the same risk and the participation ratio is $\mathrm{PR}=n$.

\subsubsection{Principal Portfolios: equivalence and decomposition}\label{sec:PP}

The Isotropic-Mean can be compared directly with the Principal Portfolios of Kelly, Malamud and Pedersen~\cite{KMP}. Despite arising from different motivations, isotropy enforcement and worst-case risk bounding, the two converge to the same solution when formulated consistently in whitened coordinates.

Their motivation is close to that of~\cite{Benichou}: the Mean-Variance allocation \eqref{eq:MV} requires estimating and inverting two large matrices, the covariance of the signals and that of the returns, and \cite{KMP} look for linear strategies that need neither. Principal Portfolios therefore replace the standard variance constraint with a worst-case bound: instead of estimating $\Var[w^\top r]$ (which requires the signal distribution), they bound the maximum variance over all signal realizations within a norm ball. In the natural asset basis, this yields:
\begin{equation}
    L^\star = \arg\max_{\|L\|_{\mathrm{op}} \leq \sigma}\;
  \Tr(L\,\Pi),
  \label{eq:PPobj}
\end{equation}
with solution $L^\star = \sigma\, \Pi^\top \left( \Pi \Pi^\top \right)^{-1/2}$, the scaled polar factor of $\Pi^\top$. The solution depends on the basis in which the bounding sphere is drawn. For a general return covariance, \cite{KMP} mention in passing that it can be drawn in the metric of the returns, for the signals as for the returns (their Internet Appendix, Section~I.A), which avoids estimating and inverting the covariance of the signals.

In the variables of \eqref{eq:cov}, which~\cite{KMP} use with the Frobenius norm to recover Mean-Variance, the same bounding sphere can be drawn in whitened coordinates: the raw predictability $\bPi$ is replaced by its normalized counterpart $\btPi$ in the trace objective, and the problem becomes:
\begin{equation}
    T^\star = \arg\max_{\| T\|_{\mathrm{op}} \leq 1}\;
  \Tr(T^\top\Pit).
  \label{eq:PPisotropic}
\end{equation}
The solution is then \emph{identical}\footnote{From $(\Pit\Pit^\top)^{-1/2} \Pit = (\Bt \Pst_{\to n}^2 \Bt^\top)^{-1/2}\Bt \Pst \Ut^\top = \Bt \Ut_{\to n}^\top$.} to the Isotropic-Mean:

\begin{theorem}[Equivalence with Principal Portfolios]\label{thm:PP}
With the bounding sphere drawn in whitened coordinates, the worst-case Principal-Portfolio allocation $\arg\max_{\|T\|_{\mathrm{op}}\le1}\Tr(T^\top\Pit)$ equals the Isotropic-Mean. The isotropy-constrained and worst-case problems have different feasible sets but the same maximizer: the scaled polar factor of $\Pit$.
\end{theorem}

The proof (operator--nuclear duality, itself a form of von Neumann's inequality) is in \cref{app:PP}. This is faithful to~\cite{KMP}: their leverage (operator-norm) constraint is, by their Eqs.~(12)--(13), identical to a worst-case Mean-Variance constraint when the return covariance is isotropic ($\Om=\sigma^2 I$), the return-whitened space with $m=n$. The Isotropic-Mean is the extension that whitens \emph{both} spaces ($m\ge n$), and the dual whitening is exactly where the equivalence appears.

The equivalence is not a coincidence. A worst case over signal realizations in a whitened ball bounds the largest gain $\sigma_1(T)$, the numerator of the amplification \eqref{eq:amplification}, and at fixed risk the allocation with the smallest largest gain is the isotropic one. Both approaches solve the same underlying problem: find the partial isometry between the two whitened spaces that best preserves the predictability structure encoded in $\Pit$.

This unification has a practical implication: the canonical portfolios $\tilde{\bw}_k$ are the common building blocks of the three approaches considered here, which combine signal-driven allocation with robustness to signal uncertainty through isotropy, worst-case bounding, or an anisotropy penalty (\cref{sec:IRMV}).

Going further, \cite{KMP} split the prediction matrix into its symmetric and antisymmetric parts, $\Pi=\Pi^{\mathrm s}+\Pi^{\mathrm a}$. A symmetric strategy draws its expected return from $\Pi^{\mathrm s}$ alone, and an antisymmetric one from $\Pi^{\mathrm a}$ alone. The simple strategy that trades each asset on its own signal has expected return $\Tr\Pi$, and the best symmetric strategy, built from the principal exposure portfolios, has expected return $\sum_k|\lambda_k|$ over the eigenvalues of $\Pi^{\mathrm s}$, so that $\Tr\Pi\le\sum_k|\lambda_k|$, with equality when $\Pi^{\mathrm s}\succeq0$ (their Propositions 5 to 7). By the same arguments these statements carry over to whitened coordinates, with $\Pit=\Pit_{\mathrm s}+\Pit_{\mathrm a}$ in place of $\Pi$: the simple strategy becomes Eigenrisk Parity, $T=I_n$, the best symmetric isotropic allocation is $T_{\mathrm s}=\operatorname{sgn}(\Pit_{\mathrm s})$, the polar factor of $\Pit_{\mathrm s}$, and the chain becomes
\begin{equation}\label{eq:split-chain}
\Tr\Pit\;\le\;\|\Pit_{\mathrm s}\|_*\;\le\;\|\Pit\|_*,
\end{equation}
the second inequality because the symmetric isotropic allocations are a subset of the isotropic ones, over which the Isotropic-Mean is optimal.

The chain \eqref{eq:split-chain} is a ladder of trust in $\Pit$. Eigenrisk Parity uses one number from $\Pit$, the sign of $\Tr\Pit$, which is positive when each signal predicts its own whitened return on average; it is the allocation of the hypothesis $\Pit\propto I_n$, own-signal predictability of equal strength across securities, the whitened counterpart of the assumption that, according to~\cite{KMP}, the literature usually makes.
The principal exposure portfolios use in addition the eigenvectors of $\Pit_{\mathrm s}$ and the sign of each eigenvalue, and the Isotropic-Mean the whole singular value decomposition, including the antisymmetric part, which no symmetric allocation can see. 

Each step up raises the Sharpe ratio in population, by the gaps in \eqref{eq:split-chain}, and requires more of $\Pit$ to be known. 
The ladder ends at the Isotropic-Mean, which uses the whole frame of $\Pit$ and none of its spectrum; \cref{sec:IRMV} moves along that remaining direction, from a flat diagonal to the spectrum.

\subsubsection{Calibrated predictors: reconciliation through the conditional mean}\label{sec:reconcile}

The three constructions, Eigenrisk Parity (ERP) \eqref{eq:ERP}, the Geometric Mean (GM) \eqref{eq:GM} and the Isotropic-Mean (IM) of \cref{thm:IM}, appear distinct. Yet, they connect once the predictor is calibrated.

For a predictor $p$ (\cref{Sec:SignalLinear}), the conditional mean is $z_p=\E[r\mid p]=\Pi_p\Xib_p^{-1} p$, and has covariance $\Gamma_p=\Pi_p\Xib_p^{-1}\Pi_p^\top$, invertible when $\Pi_p$ has full rank (these are the $z$ and $\Gamma$ of \cref{thm:IM} with the signal $s$ replaced by $p$).

Applied to $p$ in place of $s$, \cref{thm:IM}(ii) gives:
\begin{equation}
  w_{\mathrm{IM}} \propto \big(\Om^{-1}\,\#\,\Gamma_p^{-1}\big)\,z_p.
  \label{eq:ERPreturn}
\end{equation}

From there, several interesting comments follow:
\begin{itemize}
\item First, when the predictor $p$ is calibrated up to scale:
\begin{equation}\label{eq:calib}
\E[r\mid p]\propto\,p ,
\end{equation}
a property that is often desired, but not necessarily met in practice, then $\Pi_p\propto\,\Xib_p$, $z_p\propto\,p$, and $\Gamma_p\propto\,\Xib_p$. The Geometric-Mean allocation $w_{\mathrm{GM}}$ of \eqref{eq:GM} then coincides with the Isotropic-Mean $w_{\mathrm{IM}}$ of \eqref{eq:ERPreturn}: the proximity-based allocation of~\cite{QuantBasics101}, derived with no reference to canonical correlations, is exactly the Isotropic-Mean.

\item Consequently, for a calibrated predictor, the predictor covariance also carries the predictability, $\Pi_p \propto \Xib_p$. Trusting $\Xib_p$ \emph{is} implicitly trusting the predictability, and the Isotropic-Mean is then the best isotropic allocation by construction.

\item In addition, when the predictor $p$ is itself the conditional mean of returns given some signal $s$, that is when $p = z = \Pi\Xib^{-1}s$, it is calibrated by construction: $\Xib_p=\Xib_z=\Pi_z=\Gamma$, and $z_p=p=z$. This is the same situation as above: the GM construction of \eqref{eq:GM}, applied to the predictor that carries the predictability, is the Isotropic-Mean of \cref{sec:IM}, the best-aligned of all isotropic allocations.

\item On the other hand, when the predictor whitened by its own covariance is calibrated, up to scale, for the whitened returns:
\begin{equation}\label{eq:calib-w}
\E[\Om^{\ihalf}r\mid\Xib_p^{\ihalf}p]\propto \Xib_p^{\ihalf}p ;
\end{equation}
then ERP becomes the Isotropic-Mean. This states as a calibration assumption the two hypotheses behind the symmetry argument of~\cite{Benichou}: no whitened predictor predicts the whitened return of another, and each predicts its own with the same strength. Equivalently $\Pi_p\propto\Om^{\half}\Xib_p^{\half}$, so that $\Pit_p\propto I_n$, whose polar factor is $I_n$.

\end{itemize}

By construction, any isotropic allocation $T\in O(n)$ has a Sharpe ratio at most that of the Isotropic-Mean. One can ask which conditions are required to reach it:

\begin{proposition}[Attainment]\label{prop:calibration}
An isotropic allocation $T\in O(n)$ on $p$ attains $S_{\mathrm{IM}}$ if and only if $T^\top\Pit_p$ is symmetric positive semidefinite. In particular $S_{\mathrm{ERP}}=S_{\mathrm{IM}}$ if and only if $\Pit_p$ itself is; \eqref{eq:calib} and \eqref{eq:calib-w} are respectively the cases $\Pit_p\propto\Om^{\ihalf}\Xib_p^{\half}$ with $T_{\mathrm{GM}}$, and $\Pit_p\propto I_n$ with ERP.
\end{proposition}
The proof is in \cref{app:props}.

Under \eqref{eq:calib}, $S_{\mathrm{ERP}}\le S_{\mathrm{GM}}=S_{\mathrm{IM}}$, and under \eqref{eq:calib-w}, $S_{\mathrm{GM}}\le S_{\mathrm{ERP}}=S_{\mathrm{IM}}$, strictly in both cases unless $\Om$ and $\Xib_p$ commute. GM and ERP coincide exactly when $\Om$ and $\Xib_p$ commute, for $T_{\mathrm{GM}}=I_n$ exactly when $\Om^{\ihalf}\Xib_p^{\half}$ is symmetric. Both are then $T=I_n$, and $S_{\mathrm{GM}}=S_{\mathrm{ERP}}\le S_{\mathrm{IM}}$, with equality only when $\Pit_p$ is symmetric positive semidefinite.

In simpler terms, when the two covariances do not commute, choosing between ERP and the Geometric Mean is choosing the coordinates in which the predictor is believed to be calibrated: the natural assets for the Geometric Mean, the two whitened spaces for ERP. The latter, through its symmetric square roots, depends on the asset basis. The symmetry argument of~\cite{Benichou} makes this choice implicitly.

For a calibrated predictor, such as the $z$ of \cref{thm:IM}, the Isotropic-Mean is the Geometric Mean, and its distance to ERP is that of the Geometric Mean, small when the two covariances are close to commuting (\cref{fn:angle}). For a predictor far from calibrated the two covariances no longer control this distance: the Isotropic-Mean acts on the conditional mean $z_p=\Pi_p\Xib_p^{-1}p$ of \eqref{eq:ERPreturn}, and $\Pi_p\Xib_p^{-1}$ can move it arbitrarily far from both.

Which isotropic allocation to use thus depends on what can be assumed about the predictor $p$: how much of $\Pit_p$ can be trusted, and how much should be ignored.

\subsubsection{Moving-average predictors}\label{sec:ma}

The differences between ERP, GM, and IM can be pushed further for trend-following predictors, built from moving averages of the past returns of each asset (in the style of~\cite{Grebenkov_2014}). For these, we briefly augment the static setting with dynamics: let $r_t$ be stationary, with autocovariances $C_j=\Cov(r_t,r_{t-j})$, $C_0=\Om$. We take the lagged autocovariances symmetric, $C_j=C_j^\top$ for $j\ge1$\footnote{The results below use only the symmetry of the matrix $\mathcal G(a)$ defined below, at the decay $a$ of the signal (\cref{App:TF-matrices}).}: the past return of asset $k$ predicts asset $i$ as the past return of $i$ predicts $k$, so that there is no lead-lag between assets. This is not given, as $C_j$ for $j\neq0$ is in general not symmetric. Yet,  it holds for the correlated trends of a common persistence of~\cite{Grebenkov_2015}. 

The moments $\Om$, $\Xib_p$ and $\Pi_p$ are, at a given date, determined by the $C_j$. We write $\mathcal G(a)=\sum_{j\ge1}a^{j-1}C_j$ for the autocovariances weighted by the kernel of a moving average of decay $a$, and we say that the returns \emph{trend at the horizon of the signal} when $\mathcal G(a)\succeq0$: every portfolio is then positively correlated with its own moving average. It holds in particular when each diagonal entry of $\mathcal G(a)$ is at least the sum of the absolute values of the other entries of its row, each asset trending on its own past more than on that of all the others together. On a direction where the quadratic form of $\mathcal G(a)$ is negative, the returns revert at that horizon, as can happen for the spread between assets that trend together.

\begin{proposition}[Moving-average predictors]\label{prop:ema}
Let $r_t$ be stationary, with autocovariances $C_j=\Cov(r_t,r_{t-j})$ that are symmetric for $j\ge1$, $C_j=C_j^\top$, and let $p_t=\sqrt{1-a^2}\,\sum_{j\ge1}a^{j-1}r_{t-j}$ be the moving average of decay $a$ of the past returns of each asset, normalized to unit variance on white returns. Then
\begin{equation}\label{eq:ema-identity}
\Pi_p=\kappa_a\,(\Xib_p-\Om),\quad \kappa_a=\frac{\sqrt{1-a^2}}{2a} \ \text{and}\ \Pit_p=\kappa_a\,T_{\mathrm{GM}}\,\bigl(H-H^{-1}\bigr),\quad H=\bigl(\Xib_p^{\half}\Om^{-1}\Xib_p^{\half}\bigr)^{\half} .
\end{equation}
\begin{enumerate}[label=(\roman*)]
\item The canonical correlations are $\kappa_a\,|h_k-1/h_k|$, with $h_k^2$ the eigenvalues of $\Om^{-1}\Xib_p$, and Mean-Variance is $w_{\mathrm{MV}}\propto(\Om^{-1}-\Xib_p^{-1})\,p$.
\item If no $h_k$ equals one, the Isotropic-Mean is $T_{\mathrm{GM}}\,\operatorname{sgn}(H-H^{-1})$: it follows the Geometric-Mean allocation on the modes where the returns trend at the horizon of the signal, $h_k>1$, and takes the opposite position on those where they revert, $h_k<1$. In particular, if $\Xib_p\succeq\Om$ the Isotropic-Mean is the Geometric-Mean allocation, $S_{\mathrm{ERP}}\le S_{\mathrm{GM}}=S_{\mathrm{IM}}$, strictly unless $\Om$ and $\Xib_p$ commute; if $\Xib_p\preceq\Om$ it is its opposite, and $S_{\mathrm{GM}}=-S_{\mathrm{IM}}$.
\end{enumerate}
More generally, for any predictor with $\Pi_p=c_1\,\Xib_p-c_2\,\Om$, $c_1>0$, the same holds with $c_1h_k-c_2/h_k$ in place of $h_k-1/h_k$ and $c_1h_k^2=c_2$ in place of $h_k=1$: the Isotropic-Mean is the Geometric-Mean allocation when $c_1h_k^2\ge c_2$ for all $k$, and a calibrated predictor is the case $c_2=0$.
\end{proposition}
The proof is in \cref{app:props}. The constructions of \cref{sec:ERP}, GM and ERP, never estimate the cross-covariance $\Pi_p$: they use only $\Om$ and the predictor's own covariance $\Xib_p$, both estimable without reference to predictability, where the Isotropic-Mean needs $\Pi_p$. For a moving-average predictor the predictability is the excess of the covariance of the signal over that of the returns \eqref{eq:ema-identity}, and the Geometric-Mean allocation loses nothing relative to the Isotropic-Mean when the returns trend at the horizon of the signal ($\mathcal G(a)\succeq0$, equivalently $\Xib_p\succeq\Om$). ERP, close to it, loses little. A signal whose horizon does not match that of the trend has smaller canonical correlations, and the Geometric-Mean allocation is still the best isotropic allocation on it, as long as the weighted autocovariances keep their sign.
On the modes where the returns revert, both take the wrong side, and the sign of $\Xib_p-\Om$ is what they need to know.

When the autocovariances are not symmetric, the two covariances still determine the symmetric part of the predictability, $\tfrac12(\Pi_p+\Pi_p^\top)=\kappa_a(\Xib_p-\Om)$ (\cref{App:TF-matrices}), and contain nothing on its antisymmetric part, which is the lead-lag between assets. This is, in natural coordinates, the split of~\cite{KMP} into a symmetric and an antisymmetric part, used in \cref{sec:PP}.

For Agnostic Risk Parity (\cref{sec:ARP}), the covariance of the signals then carries the predictability.

\begin{proposition}[Agnostic Risk Parity on moving averages]\label{prop:arp}
Let the returns be whitened, $\Om=I_n$, let $p$ be the moving average of decay $a$ of \cref{prop:ema}, and let the returns trend at the horizon of the signal, $\Xib_p\succeq I_n$. Then $\Xib_p=I_n+\Pi_p/\kappa_a$, the matrices $\Xib_p$, $\Pi_p$ and $\Pit_p$ share their eigenvectors $\Bt_k$, and with $h_k^2$ the eigenvalues of $\Xib_p$,
\begin{equation}\label{eq:arp-weights}
\psit_k=\kappa_a\Bigl(h_k-\frac1{h_k}\Bigr),\qquad
T_{\mathrm{ARP}}=\sum_kh_k\,\Bt_k\Bt_k^\top,\qquad
h_k=\frac{\psit_k/\kappa_a+\sqrt{\psit_k^{\,2}/\kappa_a^2+4}}{2}\;\approx\;1+\frac{\psit_k}{2\kappa_a} .
\end{equation}
Agnostic Risk Parity is then diagonal in the canonical frame, with weights that increase with the canonical correlation, more slowly than it, and are at least one.
\end{proposition}
The proof is in \cref{app:props}. On moving averages, Agnostic Risk Parity is thus a point between the Isotropic-Mean and Mean-Variance (\cref{sec:IRMV}) whose setting is fixed by the decay of the signal through $\kappa_a$ rather than chosen, and which requires no estimate of $\Pi$. On a mode where the returns revert, $h_k<1$, Agnostic Risk Parity keeps the sign of the signal with a weight below one, where the Isotropic-Mean takes the opposite position. 

Two conditions are needed. With correlated returns the weights become $\sqrt{\omega_k}\,h_k$ in the common eigenbasis of $\Om$ and $\Xib_p$, when there is one, and the allocation also tilts toward the modes of large return variance, which is its dependence on the asset basis. And the identity $\Xib_p=\Om+\Pi_p/\kappa_a$ holds only for predictors built from past returns: for an exogenous predictor, a direction of large signal variance may be one of large measurement error, and the tilt then favours the noisiest signals. \Cref{prop:arp} is consistent with the backtests of~\cite{Valeyre2025}, where Agnostic Risk Parity on futures with a single exponential moving average reaches Sharpe ratios close to the theoretical values of~\cite{Grebenkov_2014}, and it gives the position, in the canonical frame, of the Agnostic Risk Parity component in the decomposition of the optimal trend-following portfolio of~\cite{Valeyre2024}.

Now, for general predictors (e.g. predictors not built from the past returns of each asset, or when the autocovariances are not symmetric), $\Pi_p$ is generally not determined by the two covariances only. Not relying on it is then a sensible choice when $\Pi_p$ is not to be trusted. In this sense the symmetry hypothesis of ERP is conservative, since it uses $\Pi_p$ only through the sign of $\Tr\Pit_p$; it is a sensible default for a predictor designed to forecast its own asset, and \cref{sec:two-budgets} takes it as the anchor from which the estimate of $\Pit$ is trusted progressively.

\subsubsection{From the reference frame to the canonical frame}\label{sec:frame-dial}

ERP and the Isotropic-Mean are both isotropic and differ only in their frame: the reference frame, which uses each whitened signal as given, against the canonical frame, which rotates the signals into the directions that predict returns. For $m=n$ the isotropic allocations are the orthogonal matrices, and the distance of \cref{sec:isotropy} measures how far an allocation rotates the given signals.

We can quantify the difference. The best-aligned isotropic allocation within a budget on that rotation:
\begin{equation}\label{eq:frame-budget}
\max_{T\in O(n)}\ \langle T,\Pit\rangle_F\qquad\text{subject to}\qquad \|T-I_n\|_F^2\le2\delta ,
\end{equation}
has a closed form. When the budget binds, the constraint is $\Tr T\ge n-\delta$, the Lagrangian is $\langle T,\Pit+\mu I_n\rangle_F$ with $\mu\ge0$, and by von Neumann's inequality its maximizer over $O(n)$ is the polar factor:
\begin{equation}\label{eq:frame-dial}
T_\mu=\polar\bigl(\Pit+\mu I_n\bigr),\qquad w_\mu\propto\Om^{\ihalf}\,T_\mu\,\Xib^{\ihalf}s .
\end{equation}
At $\mu=0$ this is the Isotropic-Mean; as $\mu\to\infty$ it is ERP; in between the canonical frame is pulled toward the reference frame by an amount set by $\mu$, and every member is isotropic.
The budget and the multiplier are related by $\delta(\mu)=n-\Tr T_\mu$, which decreases from $n-\Tr\polar(\Pit)$ at $\mu=0$ to zero as $\mu\to\infty$, where $\delta\approx\|\Pit_{\mathrm a}\|_F^2/(2\mu^2)$ with $\Pit_{\mathrm a}$ the antisymmetric part of $\Pit$.
The path $\mu\mapsto T_\mu$ is continuous, and every budget $\delta$ between the two ends is reached, as long as $\Pit+\mu I_n$ remains invertible, that is when $\Pit$ has no negative real eigenvalue. This holds in particular when the symmetric part of $\Pit$ is positive semi-definite, each whitened portfolio being predicted with the right sign by its own whitened signal. Otherwise the polar factor is not unique at each $\mu$ for which $-\mu$ is an eigenvalue of $\Pit$, and $T_\mu$ jumps there.

The budget penalizes the sign of a whitened signal without fixing it: trading a whitened portfolio against its own signal, $T_{ii}=-1$, costs $4$ in $\|T-I_n\|_F^2$, and $\mu$ is the price of such a change. The dial is also a shrinkage. With $\bar\psi=\Tr\Pit/n>0$ and $\mu=\bar\psi(1-t)/t$, $T_\mu=\polar\bigl(t\,\Pit/\bar\psi+(1-t)I_n\bigr)$, and for an estimate $\hat{\Pit}$ the matrix inside is, up to the factor $\bar\psi$, the posterior mean of $\Pit$ under a Gaussian prior centred on the hypothesis of Eigenrisk Parity, $\Pit=\bar\psi I_n$, when $t$ is the share of the dispersion of $\hat{\Pit}$ around $\bar\psi I_n$ that is not estimation noise. When the penalty is placed instead on the loadings of the assets on their own signals, $L_{ii}\ge0$ in the natural basis, the same argument gives $\polar\bigl(\Pit+\Om^{\ihalf}D_\mu\Xib^{\ihalf}\bigr)$, with $D_\mu$ diagonal and $\mu_i>0$ only where the loading would change sign.

When $\Pit$ is symmetric positive semidefinite, as when $\Om$, $\Xib$ and a symmetric positive semidefinite $\Pi$ commute, ERP is the Isotropic-Mean (\cref{prop:calibration}), $T_\mu=I_n$ for every $\mu$, and the dial is idle; the Geometric-Mean allocation of \cref{sec:ERP} is the case $\mu=0$ on a calibrated predictor. For $m>n$ the reference point $[I_n\mid0]$ requires designating $n$ of the $m$ signals as the own signals of the assets, which is natural with one signal per asset and not otherwise. The dial keeps the diagonal flat and moves the frame; \cref{sec:IRMV} constructs the complementary path, which keeps the canonical frame and moves the diagonal from flat to the predictability spectrum. What sets $\mu$ is how far the canonical frame can be trusted, which depends on the length of the sample and on the structure imposed on $\Pi$.

\subsection{Isotropy-Regularized Mean-Variance}\label{sec:IRMV}

At fixed risk, how unevenly an allocation spreads its risk is measured by the anisotropy \eqref{eq:anisotropy}, the variance of its risk spectrum:
\[
I(T)=\frac1n\sum_k\big(\sigma_k^2-\overline{\sigma^2}\big)^2 .
\]
The allocations of the previous subsections sit at its two ends. On one side, the Isotropic-Mean, like every isotropic allocation, has $I=0$: all canonical portfolios receive equal risk, regardless of their predictive strength. This minimizes the amplification of signal errors, but it ignores the spectrum: a mode with negligible predictability receives the same risk as the strongest one. 
At the other extreme, Mean-Variance copies the canonical spectrum and has $I(T_{\mathrm{MV}})=n/\mathrm{PR}-1$ \eqref{eq:ParticipationRatio}, as large as the predictability is concentrated; it maximizes the Sharpe ratio at the price of the concentration that makes it fragile. In practice, a portfolio manager may have genuine confidence in certain predictability modes and wish to tilt toward them, while still guarding against that concentration. What is needed is not a binary choice between the two ends, but a dial between them.

Our anisotropy metric provides it implicitly. We augment the Mean-Variance objective with a penalty on this measure. IRMV maximizes expected return under the variance budget and an isotropy budget,
\begin{equation}\label{eq:budgets}
\tfrac1n\Tr(TT^\top)\le1,\qquad I(T)\le2\tau .
\end{equation}
At $\tau=0$ it is the Isotropic-Mean; the isotropy budget stops binding at $\tau^+=I(T_{\mathrm{MV}})/2=\tfrac12(n/\mathrm{PR}-1)$, beyond which it is Mean-Variance. It is a trade-off between return and the amplification of signal errors. It is not built as an estimator of the predictability, although it acts on the canonical spectrum as a shrinkage does.

The variance budget always binds: below it, raising every squared gain by the same amount leaves $I$ unchanged and strictly increases the return. On its boundary $\overline{\sigma^2}=1$, and the anisotropy is the distance to the identity, $I(T)=\tfrac1n\|TT^\top-I_n\|_F^2$.\footnote{
Penalizing the distance to a free level, $\tfrac1n\|TT^\top-c I_n\|_F^2=I(T)+(\overline{\sigma^2}-c)^2$, lets the isotropy budget also confine the variance, as suggested in~\cite{BasisImmunity}; it yields the cubic \eqref{eq:cubic} with $\gamma-\lambda$ replaced by $\gamma-\lambda c$.
} 

The penalized form is therefore:
\begin{equation}\label{eq:irmv}
T_\star=\arg\max_T\;\underbrace{\tfrac{1}{\sqrt n}\Tr(T^\top\Pit)}_{\text{return}}
\;-\;\underbrace{\tfrac{\gamma}{2n}\Tr(TT^\top)}_{\text{variance}}
\;-\;\underbrace{\tfrac{\lambda}{4n}\bigl\|TT^\top-I_n\bigr\|_F^2}_{\text{anisotropy}},\qquad\lambda>0,
\end{equation}
with $\gamma$ set so that the variance budget binds. At $\lambda=0$ it is Mean-Variance; as $\lambda$ grows, it bends the allocation toward the isotropic locus.

\begin{theorem}[Global optimality and the cubic]\label{thm:irmv}
Assume $\psit_n>0$. A global maximizer of \eqref{eq:irmv} exists, shares its singular vectors with $\Pit$, and is therefore diagonal in the canonical frame: $T_\star=\Bt\,[\operatorname{diag}(\theta)\mid0]\,\Ut^\top$. Each weight is the unique positive root of the depressed cubic:
\begin{equation}\label{eq:cubic}
\lambda\theta_k^3+(\gamma-\lambda)\theta_k=\zeta_k,\qquad \zeta_k=\sqrt n\,\psit_k,
\end{equation}
and $w\propto\sum_k\theta_k\wt w_k$. As $\lambda\to0$, $\theta_k\propto\psit_k$ (Mean-Variance); as $\lambda\to\infty$, $\theta_k\to1$ (Isotropic-Mean).
\end{theorem}

The proof is provided in \cref{app:irmv}. That the optimum is diagonal is the asymmetry of \cref{Sec:CanonicalCoordinates} at work: off-diagonal entries increase both the variance and the anisotropy without contributing to the return. What matters here is that the $n$ cubics are independent, each involving only its own $\zeta_k$, and coupled only through $(\gamma,\lambda)$, which the budgets \eqref{eq:budgets} fix.

\begin{figure}[H]
\centering
\includegraphics[width=\textwidth]{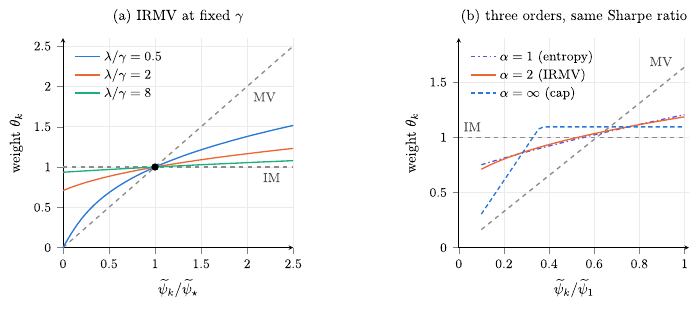}
\caption{Weight profiles between Mean-Variance and the Isotropic-Mean. (a) The root of the cubic \eqref{eq:cubic} at fixed $\gamma$: every profile passes through the pivot $(\widetilde{\psi}_\star,1)$, weak modes are lifted above the Mean-Variance line, toward a floor when $\lambda>\gamma$, and strong modes are compressed. (b) Three members of the family of \cref{cor:alpha} on the same spectrum, a floor on the effective number of bets of order $1$, $2$ and $\infty$, each set to give the Sharpe ratio halfway between the two ends. The entropy and the anisotropy give nearly the same profile; the order $\infty$ caps the strong modes and leaves the weak ones proportional to the spectrum.}
\label{fig:profiles}
\end{figure}

Three features of \eqref{eq:cubic} carry the construction (\cref{fig:profiles}).
\begin{itemize}
\item \emph{A pivot.} Setting $\theta=1$ cancels the $\lambda$-terms, so the profile passes through $P=(\psit_\star,1)$ with $\psit_\star=\gamma/\sqrt n$; $\psit_\star$ is the break-even predictability at which copying and flattening prescribe the same weight. At fixed $\gamma$ the point $P$ is independent of $\lambda$ and the profile rotates about it as $\lambda$ grows, from the Mean-Variance line to the flat isotropic level. With $\gamma$ set by the variance budget $P$ moves with $\lambda$, from the root-mean-square of the $\psit_k$ as $\lambda\to0$ to their mean as $\lambda\to\infty$.
\item \emph{A floor.} Below $P$, weak modes are lifted above the Mean-Variance line, and when $\lambda>\gamma$ they stay above $\sqrt{1-\gamma/\lambda}$ rather than collapsing to zero.
\item \emph{A cube root.} Above $P$, strong modes are compressed: $\theta\sim(\zeta/\lambda)^{1/3}$, so the most predictable modes grow only as the cube root of their apparent strength, a sublinear response that linear shrinkage of the spectrum does not give. It is the signature of the quartic penalty.
\end{itemize}
Two consequences follow. First, in the budget-constrained form, $\theta$ depends only on the \emph{shape} of the spectrum: rescaling every $\zeta_k$ rescales $(\gamma,\lambda)$ and leaves $\theta$ unchanged, so IRMV, like Mean-Variance at fixed risk, never needs the overall signal strength, typically the hardest quantity to estimate. Second, IRMV always lies between the two corners in amplification: from the cubic, $\zeta/\theta=\lambda\theta^2+\gamma-\lambda$ increases with $\theta$, so $\theta_k/\zeta_k$ decreases along the spectrum, the weights are more even than the $\psit_k$, and $1\le A(T_\star)\le A(T_{\mathrm{MV}})$ for every $\lambda$. The Sharpe ratio is $S_\star=\sum_k\theta_k\psit_k\big/\|\theta\|_2$, equal to $S_{\mathrm{MV}}$ at $\theta\propto\psit$ and to $S_{\mathrm{IM}}$ at $\theta=1$.

At unit variance, the anisotropy of the allocation is the inverse participation ratio of the risk it carries, $I(T)=n/\mathrm{PR}(\theta^2)-1$, so the isotropy budget is a floor on that participation ratio, $\mathrm{PR}(\theta^2)\ge n/(1+2\tau)$: a target effective number of bets, the order-$2$ member of \eqref{eq:hill}. Below $\tau^+$, IRMV raises the participation ratio of risk from $\mathrm{PR}$ to $n/(1+2\tau)$, which is the rotation of \cref{fig:profiles} seen as a climb in participation. Concentrated spectra trigger the regularization even at moderate $\tau$; whether that helps depends on whether the concentration is real.
When the budget is tight the floor funds every mode, including those with negligible predictability. The budget decides how evenly risk is spread among the modes that are funded; it cannot decide which modes to fund. %

\phantomsection\label{rem:truncation}%
The two operations can be separated, for every allocation of this section that works in the canonical frame. The modes to fund are chosen first, from the spectrum, and isotropy, IRMV or a floor on $N_\alpha$ is applied within them: with $K\le n$ retained canonical modes, the allocation is restricted to them, $T=P_KT$ with $P_K=\sum_{k\le K}\Bt_k\Bt_k^\top$, and $I_n$ is replaced by $P_K$ in the penalty. For IRMV this is the problem of \cref{thm:irmv} in dimension $K$, with $\Pit$ replaced by $P_K\Pit$ and $n$ by $K$, so the theorem applies as stated and $\theta_k=0$ for $k>K$; the Isotropic-Mean becomes the partial isometry $\sum_{k\le K}\Bt_k\Ut_k^\top$. Principal Portfolios~\cite{KMP} and canonical portfolios~\cite{FTZ} both proceed this way, truncating the spectrum first and allocating on the retained modes, and the Isotropic-Mean is the case where all modes are kept. Selecting modes requires the canonical frame, hence $\Pi$: ERP and the Geometric Mean, which do not use it, fund every direction, including those without predictability, and their isotropy is spread over the whole space. In population the choice of $K$ is trivial, Mean-Variance giving nothing to a mode without predictability; in sample it becomes the question of which estimated canonical correlations are distinguishable from noise.

The result is not specific to the anisotropy. It extends to every order of diversification, as the following remark and corollary show.

\begin{remark}[Other orders of diversification]\label{rem:orders}
At unit variance the anisotropy is tied to the effective number of bets of order $2$, $I(T)=n/N_2(T)-1$, one member of the family $N_\alpha$ of \eqref{eq:hill}, and nothing in the frame alignment of \cref{thm:irmv} is specific to that order. The proof uses the penalty only to bound the penalty of the spectrum of $TT^\top$ below by the penalty of its diagonal in the canonical frame, and that bound holds for every Schur-convex function of the spectrum (\cref{rem:schur}), in particular for $-\ln N_\alpha$ at any order. The isotropy budget can therefore be replaced by a floor on the effective number of bets of any order.
\end{remark}

\begin{corollary}[Diversification-regularized Mean-Variance of any order]\label{cor:alpha}
Assume $\psit_n>0$, fix $\alpha>1$ (for $\alpha=1$, see \cref{rem:schur}) and replace the isotropy budget in \eqref{eq:budgets} by a floor on the effective number of bets, $N_\alpha(T)\ge\nu$. The maximizer is diagonal in the canonical frame, $T_\star=\Bt[\operatorname{diag}(\theta)\mid0]\Ut^\top$, and each weight is the unique positive root of
\begin{equation}\label{eq:alpha-profile}
\gamma\,\theta_k+\eta\,\theta_k^{2\alpha-1}=\zeta_k ,
\end{equation}
with $\eta\ge0$, $\gamma$ of either sign, and $(\gamma,\eta)$ fixed by the two budgets. The profile is monotone in $\psit_k$ and more even than the spectrum; $\alpha=2$ is IRMV, with $(\gamma,\eta)$ the $(\gamma-\lambda,\lambda)$ of \eqref{eq:cubic}, and $\alpha\to\infty$ gives the cap $\theta_k=\min(\zeta_k/\gamma,\,c)$.
\end{corollary}

For every order the optimum is diagonal in the canonical frame, a monotone shrinkage of the canonical spectrum. What is specific to the order $2$ is the cubic, the penalty being a Frobenius distance to the isotropic locus. At order $1$, the entropy penalty of Meucci's mean--diversification frontier~\cite{Meucci2009}, the stationarity condition is solved by the Lambert function instead (\cref{rem:schur}). The proof of \cref{cor:alpha} is in \cref{app:irmv}. The dial of this section is thus, for a signal-driven strategy, the mean--diversification frontier of~\cite{Meucci2009}, with the effective number of bets measured in the frame of the allocation itself and not in the principal components of the return covariance, and with the frontier in closed form.

\begin{remark}[Schatten norms and Principal Portfolios]\label{rem:schatten}
The floors of \cref{cor:alpha} are bounds on Schatten norms. With $\|T\|_p=(\sum_k\sigma_k(T)^p)^{1/p}$ the Schatten norm of order $p$, so that $\|T\|_2=\|T\|_F$ and $\|T\|_\infty=\|T\|_{\mathrm{op}}$, the effective number of bets is $N_\alpha(T)=(\|T\|_2/\|T\|_{2\alpha})^{2\alpha/(\alpha-1)}$, and at unit variance the floor $N_\alpha(T)\ge\nu$ is a bound on $\|T\|_{2\alpha}$; for IRMV it is a bound on $\|T\|_4$. The family of \cref{cor:alpha} is thus Mean-Variance under two Schatten budgets, one on $\|T\|_2$ for the variance and one on $\|T\|_{2\alpha}$ for the diversification.

Kelly, Malamud and Pedersen~\cite[Proposition~11]{KMP} solve the problem with a single Schatten budget, $\|L\|_p\le1$, in their coordinates. Written in whitened coordinates, where their $p=2$ is Mean-Variance (their Internet Appendix, Section~I.C) and their $p=\infty$ the Isotropic-Mean (\cref{thm:PP}), its solution is the power law $\theta_k\propto\psit_k^{\,1/(p-1)}$. This is \eqref{eq:alpha-profile} with $\gamma=0$ and $p=2\alpha$: for each order, it is the member of our family at one level of the floor, and for $p=4$ it is the cubic \eqref{eq:cubic} with $\gamma=\lambda$, the cube root $\theta_k\propto\psit_k^{\,1/3}$. With a single budget the profile passes through the origin, and a mode receives risk in proportion to a power of its predictability. The second budget adds the linear term of \eqref{eq:alpha-profile}, which gives the pivot and the floor of \cref{fig:profiles}. The truncation to $K$ modes in their proposition is the selection of modes described above.

The Sharpe ratios of this section are themselves Schatten norms of $\Pit$: $S_{\mathrm{MV}}=\|\Pit\|_2$ and $S_{\mathrm{IM}}=\|\Pit\|_1/\sqrt n$\footnote{The Sharpe ratio of IRMV is not a Schatten norm. At a given isotropy budget $\tau$ it is, up to the factor $\sqrt n$, the support function of the set of admissible allocations, hence also a unitarily invariant norm of $\Pit$, which increases with $\tau$ from $S_{\mathrm{IM}}$ to $S_{\mathrm{MV}}$.}, and the last two terms of the chain \eqref{eq:split-chain} are nuclear norms. The derivations are in \cref{app:schatten}.
\end{remark}

\subsection{Two budgets: frame and diagonal}\label{sec:two-budgets}

The two dials of this section express two separate beliefs about $\Pit$. The frame budget of \cref{sec:frame-dial}, $\|T-R\|_F^2\le2\delta$, sets how far the frame of $\Pit$ is trusted over a reference; the isotropy budget of \cref{sec:IRMV}, $I(T)\le2\tau$, sets how much of its spectrum is trusted, and so how strongly the risk follows the differences in predictability. The two can be imposed together, with the distance in the frame budget measured from any anchor $R$, an allocation that stands for a hypothesis held before the data.

At unit risk, we consider:
\begin{equation}\label{eq:two-budgets}
\max_T\ \langle T,\Pit\rangle_F\qquad\text{subject to}\qquad \tfrac1n\Tr(TT^\top)=1,\qquad I(T)\le2\tau,\qquad \|T-R\|_F^2\le2\delta .
\end{equation}

\begin{proposition}[Two budgets]\label{prop:two-budgets}
Let $\mu\ge0$ and $\lambda\ge0$ be the multipliers of the frame budget and of the isotropy budget, and let $\Pit+\mu R=B_\mu\,\operatorname{diag}(\zeta_k)\,U_\mu^\top$ be a singular value decomposition, with $\zeta_n>0$. The allocation
\begin{equation}\label{eq:two-budgets-sol}
T(\mu,\lambda)=B_\mu\,\operatorname{diag}(\theta_k)\,U_\mu^\top ,
\end{equation}
with $\theta_k$ the root of \eqref{eq:cubic} in which the canonical correlations $\psit_k$ are replaced by $\zeta_k$ and $\gamma$ is set so that the risk is one, solves \eqref{eq:two-budgets} at the budgets it attains, $2\tau=I(T(\mu,\lambda))$ and $2\delta=\|T(\mu,\lambda)-R\|_F^2$. It is IRMV applied to $\Pit+\mu R$ in place of $\Pit$.
\end{proposition}
The proof is in \cref{app:props}. The budgets reached this way need not cover every pair $(\tau,\delta)$: the problem is not convex, and the path can jump as in \cref{sec:frame-dial}.

The edges of the parameter square are the constructions met so far. At $\mu=0$ the frame budget does not bind and $T(0,\lambda)$ is IRMV, from the Isotropic-Mean to Mean-Variance. As $\lambda\to\infty$ the diagonal is flat and $T(\mu,\infty)=\polar(\Pit+\mu R)$, which for $R=I_n$ is the dial \eqref{eq:frame-dial}. At $\lambda=0$ the isotropy budget does not bind and $T(\mu,0)\propto\Pit+\mu R$: in weights, the Mean-Variance portfolio plus $\mu$ times the anchor, which is Mean-Variance under a tracking budget relative to the anchor. As $\mu\to\infty$ the solution tends to the anchor, $R$ itself at $\lambda=0$ and $\polar(R)$ at $\lambda=\infty$.

The anchors are the allocations of this section that replace an estimate by a hypothesis, on $\Pit$ or, for Agnostic Risk Parity, on $\Xib_p$, all defined for $m=n$:
\begin{center}
\footnotesize
\begin{tabular}{llll}
\hline
Anchor $R$ & Hypothesis & $\mu\to\infty$, $\lambda=0$ & $\mu\to\infty$, $\lambda=\infty$ \\
\hline
$I_n$ & $\Pit\propto I_n$ & ERP & ERP \\
$T_{\mathrm{GM}}$ & calibrated predictor, $\Pi\propto\Xib_p$ & GM & GM \\
$T_{\mathrm s}$ & only the symmetric part of $\Pit$ & PEP & PEP \\
$\Xib_p^{\half}$ & $\Xib_p\propto I_n$, signals not whitened & ARP & ERP \\
\hline
\end{tabular}
\end{center}

Agnostic Risk Parity, ERP under $\Xib_p\propto I_n$, is $\Xib_p^{\half}$ in the true whitened coordinates, the only anchor that is not isotropic; the isotropy budget turns it into ERP, the polar factor of a symmetric positive definite matrix being the identity. The anchor $T_{\mathrm{GM}}$ uses only $\Om$ and $\Xib_p$, and is intrinsic: with it, the frame budget is measured from a reference that does not depend on the asset basis. The anchor $T_{\mathrm s}$ is itself an estimate, which trusts the symmetric part of $\Pit$ more than the antisymmetric part. With any anchor, $\mu$ sets how far the estimate of $\Pit$ is trusted over the hypothesis, and $\lambda$ how much of its spectrum is kept.

The two budgets act on different features only when the frame of $\Pit$ differs from that of the anchor. When $\Pit=T_RD$ with $D$ symmetric positive semidefinite and $R=T_R$, the matrix $\Pit+\mu R=T_R(D+\mu I_n)$ keeps the frame of the anchor and the eigenvectors of $D$, with eigenvalues raised by $\mu$: the frame budget does not rotate, it flattens the profile, as the isotropy budget does, and the two budgets act on the same feature. With $R=I_n$ this is the case of a symmetric positive semidefinite $\Pit$; with $R=T_{\mathrm{GM}}$ it is the case of moving-average predictors when the returns trend at the horizon of the signal, $\Pit_p=\kappa_a T_{\mathrm{GM}}(H-H^{-1})$ by \cref{prop:ema} of \cref{sec:ma}. The second dimension is needed when $\Pit$ departs from the frame of every anchor, as with cross-asset effects, where the signal of one asset predicts the returns of others.

\newpage
\subsection{A worked example}\label{sec:example}

The constructions of this section can be followed on a small example, computed in population. We take $n=12$ assets in three sectors of four, with returns
\begin{equation}\label{eq:example-model}
r_t=\mu_t+\varepsilon_t+\ell\,L\,\varepsilon_{t-1},\qquad \mu_t=\phi\,\mu_{t-1}+\eta_t ,
\end{equation}
where $\mu_t$ is a persistent trend of covariance $\Sigma_\mu$, with $\phi=0.98$, $\varepsilon_t$ is a white noise of covariance $\Sigma_\varepsilon$, and the last term lets each asset follow, with a strength $\ell$, the noise of the previous day of the corresponding asset of the preceding sector. The noise has a correlation of $0.6$ within a sector and $0.25$ across sectors, with volatilities between $0.8$ and $1.6$. The trend is of low rank by construction: it is carried by three factors that are not the sectors, and accounts for $0.3\%$ of the variance of the returns\footnote{
The three factors have loadings $1$, $\cos(\pi(i-\half)/n)$ and $\cos(3\pi(i-\half)/n)$ on asset $i$ and variances $0.0030$, $0.0018$ and $0.0009$, and $\Sigma_\mu$ adds $0.0002\,I_n$ to them. The matrix $L$ has the entries $L_{i,i-4}=v_i/v_{i-4}$, indices taken modulo $n$, with $v_i$ the volatility of the noise of asset $i$.
}. The predictor is the moving average of \cref{prop:ema} with decay $a=0.95$, one per asset, so that $m=n$.

The autocovariances are $C_0=\Sigma_\mu+\Sigma_\varepsilon+\ell^2L\Sigma_\varepsilon L^\top$, $C_1=\phi\,\Sigma_\mu+\ell\,L\Sigma_\varepsilon$ and $C_j=\phi^j\Sigma_\mu$ for $j\ge2$, and \cref{App:TF-matrices} gives the three matrices in closed form:
\begin{equation}\label{eq:example-moments}
\mathcal G(a)=\frac{\phi}{1-a\phi}\,\Sigma_\mu+\ell\,L\Sigma_\varepsilon,\qquad \Om=C_0,\qquad \Xib_p=\Om+a\bigl(\mathcal G(a)+\mathcal G(a)^\top\bigr),\qquad \Pi_p=\sqrt{1-a^2}\,\mathcal G(a).
\end{equation}
Every number below is a population value computed from these three matrices, and nothing is estimated. Sharpe ratios are given relative to that of Mean-Variance, which is the largest by construction. With daily returns it is $0.068$ per day at $\ell=0$ and $0.080$ at $\ell=0.04$, about $1.1$ and $1.3$ per year.

\begin{figure}[!htb]
\centering
\includegraphics[width=\textwidth]{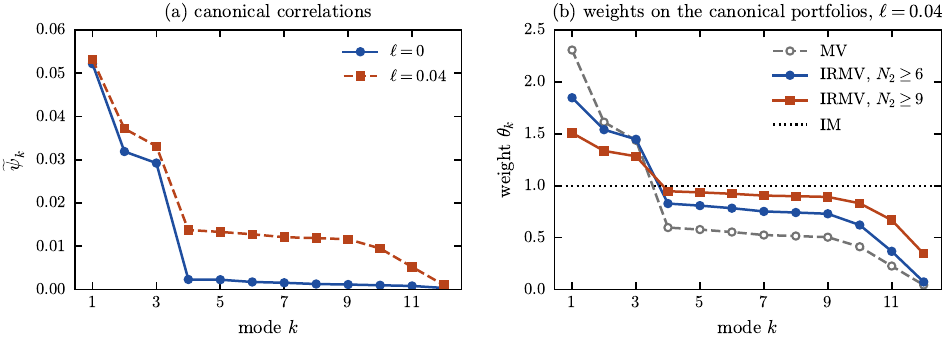}
\caption{The example \eqref{eq:example-model}. (a) Canonical correlations without and with the lead-lag term. (b) Weights on the canonical portfolios at $\ell=0.04$, at unit risk: Mean-Variance copies the spectrum, the Isotropic-Mean is flat, and IRMV is shown for two floors on the effective number of bets.}
\label{fig:example-spectrum}
\end{figure}

At $\ell=0$ the autocovariances are symmetric and the returns trend at the horizon of the signal, $\Xib_p\succeq\Om$: this is the setting of \cref{prop:ema}. The two covariances do not commute, $\|\Om\Xib_p-\Xib_p\Om\|_F/\|\Om\Xib_p\|_F=3.5\%$, and yet the three isotropic allocations cannot be told apart (\cref{tab:example}): the Geometric-Mean allocation is the Isotropic-Mean, as the proposition states, and ERP is within $3\cdot10^{-4}$ of them in relative Sharpe ratio. The canonical spectrum has three modes, those of the trend, between $0.03$ and $0.05$, and nine below $0.002$ (\cref{fig:example-spectrum}a). The Isotropic-Mean spreads its risk evenly over the twelve and keeps $53\%$ of the Sharpe ratio of Mean-Variance. Restricted to the three leading modes, as in \cref{rem:truncation}, it keeps $96\%$. Agnostic Risk Parity keeps $50\%$: the returns are correlated here, and its diagonal $\Xib_p^{\half}$ also follows the variance of the returns, the first of the two conditions that follow \cref{prop:arp}.

\begin{table}[!htb]
\centering
\footnotesize
\begin{tabular}{lcccccc}
\hline
 & \multicolumn{3}{c}{$\ell=0$} & \multicolumn{3}{c}{$\ell=0.04$} \\
 & $S/S_{\mathrm{MV}}$ & $N_2$ & $A$ & $S/S_{\mathrm{MV}}$ & $N_2$ & $A$ \\
\hline
MV & 1.000 & 2.3 & 2.66 & 1.000 & 3.6 & 2.31 \\
IRMV, $N_2\ge6$ & 0.839 & 6.0 & 1.82 & 0.975 & 6.0 & 1.85 \\
IM $=$ PP & 0.533 & 12.0 & 1.00 & 0.775 & 12.0 & 1.00 \\
IM on three modes & 0.963 & 3.0 & 2.00 & 0.893 & 3.0 & 2.00 \\
PEP & 0.533 & 12.0 & 1.00 & 0.633 & 12.0 & 1.00 \\
GM & 0.533 & 12.0 & 1.00 & 0.443 & 12.0 & 1.00 \\
ERP & 0.533 & 12.0 & 1.00 & 0.443 & 12.0 & 1.00 \\
ARP & 0.502 & 4.3 & 2.26 & 0.460 & 4.0 & 2.31 \\
\hline
\end{tabular}
\caption{Sharpe ratio relative to Mean-Variance at the same $\ell$, effective number of bets $N_2$ and amplification $A$ in the example \eqref{eq:example-model}, without and with the lead-lag term. IRMV is taken with the floor $N_2\ge6$, and the Isotropic-Mean on three modes is the truncation of \cref{rem:truncation} with $K=3$.}
\label{tab:example}
\end{table}

\begin{figure}[!htb]
\centering
\includegraphics[width=0.7\textwidth]{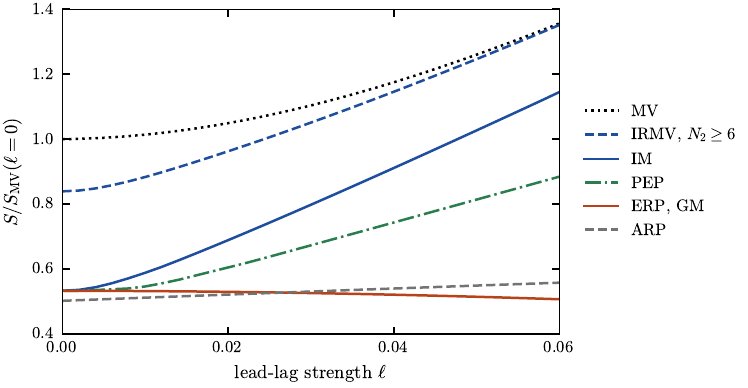}
\caption{The ladder \eqref{eq:split-chain} in the example: Sharpe ratios relative to that of Mean-Variance at $\ell=0$, as the lead-lag strength $\ell$ grows. At $\ell=0$ the isotropic allocations coincide (\cref{prop:ema}); ERP and the Geometric-Mean allocation remain superposed throughout. IRMV is taken with the floor $N_2\ge6$ of \cref{tab:example}.}
\label{fig:example-ladder}
\end{figure}

As $\ell$ grows the autocovariances are no longer symmetric. The whitened predictability acquires an antisymmetric part, $38\%$ of its Frobenius norm at $\ell=0.04$, and $\Xib_p-\Om$ is no longer positive semidefinite: on some modes the returns revert at the horizon of the signal. The nine weak modes of the spectrum rise to about $0.012$ (\cref{fig:example-spectrum}a), and the ladder \eqref{eq:split-chain} opens (\cref{fig:example-ladder}). At $\ell=0.04$, $\Tr\Pit=0.123$, $\|\Pit_{\mathrm s}\|_*=0.175$ and $\|\Pit\|_*=0.215$: ERP and the Geometric-Mean allocation, still indistinguishable, keep $44\%$ of the Sharpe ratio of Mean-Variance, the principal exposure portfolios $63\%$ and the Isotropic-Mean $78\%$.

The predictability brought by the lead-lag term lies outside the reference frame: $\Tr\Pit$ hardly moves with $\ell$, from $0.126$ to $0.123$, while the nuclear norm of $\Pit$ rises from $0.126$ to $0.215$. In absolute terms the Sharpe ratio of ERP is therefore nearly unchanged, $\Tr\Pit/\sqrt n$ going from $0.036$ to $0.035$ per day, and so is that of the Geometric Mean. That of Agnostic Risk Parity rises slightly. \Cref{fig:example-ladder} shows these levels, every Sharpe ratio being divided by that of Mean-Variance at $\ell=0$.

\begin{figure}[!htb]
\centering
\includegraphics[width=\textwidth]{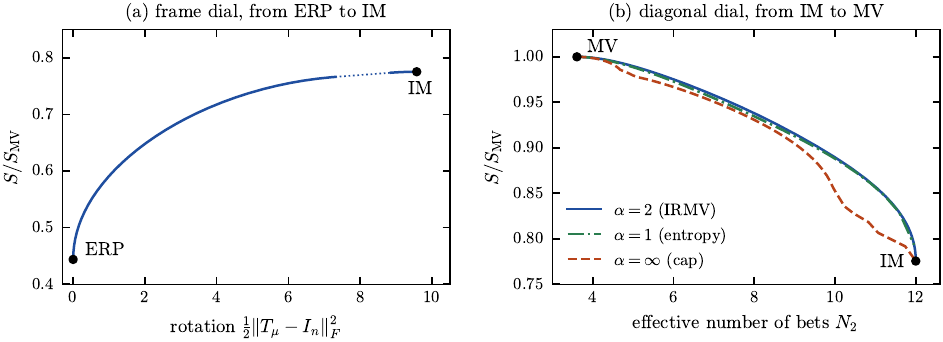}
\caption{The two dials at $\ell=0.04$. (a) The frame dial \eqref{eq:frame-dial}: Sharpe ratio along $T_\mu$ against its rotation from the reference frame; the dotted segment is the jump of the polar factor. (b) The diagonal dial: Sharpe ratio against the effective number of bets $N_2$ for the floors of order $2$, $1$ and $\infty$ of \cref{cor:alpha}.}
\label{fig:example-dials}
\end{figure}

The two dials can then be followed at $\ell=0.04$ (\cref{fig:example-dials}). Along the frame dial \eqref{eq:frame-dial}, $T_\mu=\polar(\Pit+\mu I_n)$ goes from ERP to the Isotropic-Mean, at a distance $\tfrac12\|T_{\mathrm{IM}}-I_n\|_F^2=9.6$ from the reference, and its Sharpe ratio rises from $44\%$ to $78\%$ of that of Mean-Variance; half of that gain is reached at a rotation of $1.3$. The path has one jump, at $\mu=0.0013$, where $-\mu$ is a real eigenvalue of $\Pit$, as described in \cref{sec:frame-dial}. Along the diagonal dial, IRMV goes from the Isotropic-Mean to Mean-Variance, whose effective number of bets is $3.6$. A floor $N_2\ge6$ keeps $97.5\%$ of the Sharpe ratio of Mean-Variance and a floor $N_2\ge9$ keeps $91.5\%$ (\cref{fig:example-spectrum}b shows the two profiles). For a given $N_2$ the entropy member of \cref{cor:alpha} is within $0.4\%$ of IRMV, and the cap, the order $\infty$, within $5\%$.

The sizes of these gaps depend on the parameters of the example. What does not is the order in which the information is used: the two covariances for ERP and the Geometric Mean, the symmetric part of $\Pit$ for the principal exposure portfolios, its frame for the Isotropic-Mean and its spectrum for IRMV and Mean-Variance.

\newpage
\subsection{Summary}\label{sec:alloc-summary}

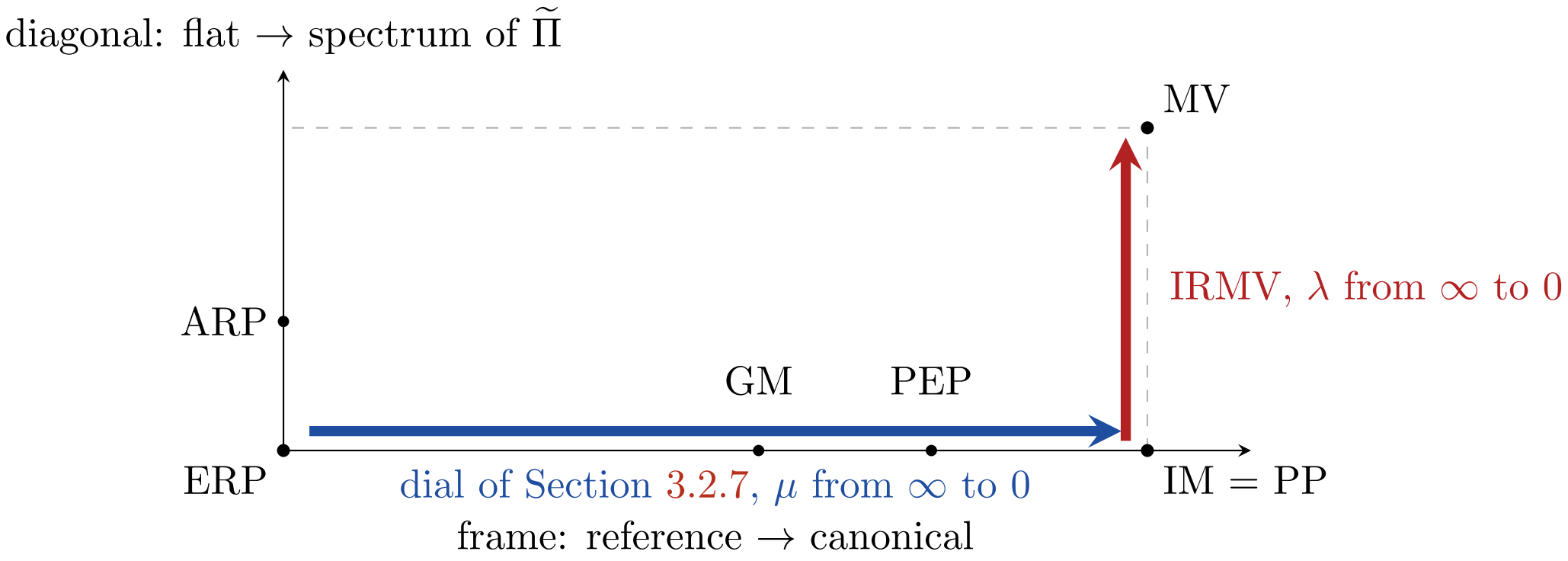
\begin{figure}[H]
\centering
\definecolor{dialA}{RGB}{31,78,160}\definecolor{dialB}{RGB}{178,34,34}
\begin{tikzpicture}[x=7.5cm,y=2.8cm,>=stealth,font=\small]
\draw[->] (0,0) -- (1.12,0);
\node[below] at (0.5,-0.17) {frame: reference $\to$ canonical};
\draw[->] (0,0) -- (0,1.18) node[above,align=center]{diagonal: flat $\to$ spectrum of $\Pit$};
\draw[gray!60,dashed] (1,0) -- (1,1) -- (0,1);
\draw[line width=2.5pt,->,color=dialA] (0.03,0.06) -- (0.97,0.06);
\node[below,text=dialA] at (0.5,-0.01) {dial of \cref{sec:frame-dial}, $\mu$ from $\infty$ to $0$};
\draw[line width=2.5pt,->,color=dialB] (0.975,0.03) -- (0.975,0.97) node[pos=0.5,right=6pt,text=dialB]{IRMV, $\lambda$ from $\infty$ to $0$};
\fill (0,0) circle (1.6pt) node[below left]{ERP};
\fill (1,0) circle (1.6pt) node[below right]{IM $=$ PP};
\fill (1,1) circle (1.6pt) node[above right]{MV};
\fill (0.55,0) circle (1.4pt) node[above=10pt]{GM};
\fill (0.75,0) circle (1.4pt) node[above=10pt]{PEP};
\fill (0,0.4) circle (1.4pt) node[left]{ARP};
\end{tikzpicture}
\caption{The allocations of \cref{sec:allocations} by frame and diagonal; positions along each axis are schematic. IRMV and the floors on $N_\alpha$ of \cref{cor:alpha} move along the right edge. Agnostic Risk Parity, ERP under $\Xib_p\propto I_n$, keeps the reference frame with the diagonal $\Xib_p^{\half}$ (\cref{sec:ARP}).}
\label{fig:map}
\end{figure}

Every allocation is a frame together with the diagonal it places in that frame, $T=QP$ with $Q$ orthogonal and $P=(T^\top T)^{\half}$, and the two factors play different roles: the risk and its spread across modes depend only on $P$, while the frame enters only through the alignment $\Tr(PQ^\top\Pit)$. \Cref{fig:map} places the allocations of this section on the corresponding two axes. Along the horizontal axis the frame turns from the reference frame to the canonical frame, which is the dial of \cref{sec:frame-dial}; along the vertical axis the diagonal goes from flat to a copy of the predictability spectrum, which is the dial of \cref{sec:IRMV}. The isotropic allocations lie on the bottom edge, Mean-Variance at the far corner. Moving right requires the frame of $\Pit$ and moving up its spectrum. Along each dial the population Sharpe ratio increases toward Mean-Variance, and so does the reliance on an estimate of $\Pit$, from the corner of Eigenrisk Parity, which requires only the sign of $\Tr\Pit$.
\Cref{sec:two-budgets} joins the two dials into one family, which fills the region between the Isotropic-Mean, Mean-Variance and an anchor, one of ERP, GM, PEP or ARP.

\begin{table}[H]
\centering
\footnotesize\setlength{\tabcolsep}{3.5pt}
\begin{adjustbox}{max width=\textwidth}
\begin{tabular}{lllllll}
\hline
 & Frame & Diagonal & Anisotropy & Amplif. & Sharpe & Intrinsic \\
\hline
MV & canonical & $\psit_k$ (copy) & $n/\mathrm{PR}-1$ & $\sqrt n\,\psit_1/\|\psit\|_2$ & $\|\psit\|_2$ & yes \\
IRMV & canonical & root of \eqref{eq:cubic} & $2\tau$ & between & $\sum_k\theta_k\psit_k/\|\theta\|_2$ & yes \\
IM $=$ PP & canonical & flat & $0$ & $1$ & $\sum_k\psit_k/\sqrt n$ & yes \\
GM & $\Om^{\ihalf}\Xib_p^{\half}$ & flat & $0$ & $1$ & $\Tr(T_{\mathrm{GM}}^\top\Pit_p)/\sqrt n$ & yes \\
PEP & that of $\Pit_{\mathrm s}$ & flat & $0$ & $1$ & $\|\Pit_{\mathrm s}\|_*/\sqrt n$ & no \\
ERP & reference & flat & $0$ & $1$ & $\Tr(\Pit)/\sqrt n$ & no \\
ARP & reference & $\Xib_p^{\half}$ & from $\Xib_p$ & from $\Xib_p$ & $\Tr(T\Pit_p)/\|T\|_F$ & no \\
\hline
\end{tabular}
\end{adjustbox}
\caption{Allocations as a frame and a diagonal. At unit mean risk the anisotropy is $n/N_2-1$ and the amplification $\sqrt{n/N_\infty}$, in terms of the effective numbers of bets \eqref{eq:hill}. Principal Portfolios are taken with the ball in whitened coordinates (\cref{thm:PP}), and the principal exposure portfolios (PEP) in the same coordinates (\cref{sec:PP}); GM, PEP, ERP and ARP are defined for $m=n$, and GM is intrinsic for redefinitions that act on the assets and the predictor together (\cref{app:intrinsic}). What each allocation requires from the data is summarized in \cref{tab:uses}.}
\label{tab:allocations}
\end{table}

\newpage
\section{Conclusion}\label{sec:conclusion}

We have given signal-driven allocation a geometry. In whitened coordinates a strategy linear in the signals is a single matrix, whose norm is its risk and whose alignment with the whitened predictability $\Pit$ is its expected return, and every allocation is a choice of directions and of the weights placed on them. Mean-Variance, Eigenrisk Parity, the Geometric-Mean allocation, Principal Portfolios and the canonical portfolios are distinguished by how their directions and weights relate to the canonical frame and spectrum of $\Pit$. The isotropic allocations are the partial isometries; the best aligned of them, the Isotropic-Mean, extends Eigenrisk Parity beyond as many signals as assets, removes its dependence on the basis, and coincides with Principal Portfolios when the bounding ball is drawn in whitened coordinates. Between Mean-Variance and the Isotropic-Mean lies a dial of allocations, aligned with the canonical frame, given by $n$ scalar equations and set by a penalty on the spread of risk; IRMV is the one that bounds the anisotropy, and other measures of diversification give a family of such dials.

The geometry also says what each allocation needs from the data. Eigenrisk Parity and the Geometric Mean need the two covariances $\Om$ and $\Xib$. The Isotropic-Mean needs in addition the frame of $\Pit$, and Mean-Variance and the allocations along the dial between them its spectrum as well. The frame budget of \cref{sec:frame-dial} and the isotropy budget of \cref{sec:IRMV} set how much of each is used, and together they cover the region between the Isotropic-Mean, Mean-Variance and an anchor that uses neither (\cref{sec:two-budgets}). \Cref{tab:uses} gathers these requirements.

\begin{table}[!htb]
\centering
\footnotesize
\begin{tabularx}{\textwidth}{l>{\raggedright\arraybackslash}p{3.3cm}>{\raggedright\arraybackslash}X>{\raggedright\arraybackslash}X}
\hline
 & Needs & Loses nothing when & Does not use \\
\hline
ARP & $\Om$ & $\Xib_p\propto I_n$ (it is then ERP) & $\Xib_p$, $\Pit$ \\
ERP & $\Om$, $\Xib_p$ & $\Pit$ is symmetric positive semidefinite (it is then the Isotropic-Mean) & $\Pit$ \\
GM & $\Om$, $\Xib_p$ & the predictor is calibrated, or is a moving average on trending returns (it is then the Isotropic-Mean) & $\Pit$ \\
PEP & $\Om$, $\Xib_p$, symmetric part of $\Pit$ & $\Pit$ is symmetric (it is then the Isotropic-Mean) & the antisymmetric part of $\Pit$, its spectrum \\
IM $=$ PP & $\Om$, $\Xib$, frame of $\Pit$ & the canonical spectrum is flat (it is then Mean-Variance) & the spectrum of $\Pit$ \\
IRMV & $\Om$, $\Xib$, frame and spectrum of $\Pit$, a floor on $N_2$ & the floor does not bind (it is then Mean-Variance) & part of the spectrum, as set by the floor \\
MV & $\Om$, $\Xib$, frame and spectrum of $\Pit$ & always, in population & \\
\hline
\end{tabularx}
\caption{What each allocation requires from the data, when it loses nothing to the next one, and what it leaves unused. ARP, ERP and the Geometric Mean use $\Pit$ only through the sign of their expected return. Principal Portfolios are taken with the ball in whitened coordinates (\cref{thm:PP}); ARP, ERP, GM and PEP are defined for $m=n$. The conditions are those of \cref{prop:calibration,prop:ema} and of \cref{sec:PP}.}
\label{tab:uses}
\end{table}

Two questions about the predictor are answered in population.
\begin{itemize}
\item Does $\Pi$ carry information beyond the covariances? For a moving average of the asset's own returns, without lead-lag between assets, it does not: the predictability is the excess of the covariance of the signal over that of the returns (\cref{prop:ema}), and the Geometric-Mean allocation is already the Isotropic-Mean when the returns trend at the horizon of the signal. More generally, Eigenrisk Parity attains the Isotropic-Mean exactly when the whitened predictability is symmetric positive semidefinite (\cref{prop:calibration}). In these cases the isotropic allocations that do not use $\Pi$ lose nothing to the Isotropic-Mean.
\item Do all the canonical modes deserve capital? This is a separate question, which no constraint on the spread of risk can answer: the modes to fund are chosen from the spectrum, and the isotropic allocations or IRMV are applied within them (\cref{rem:truncation}).
\end{itemize}
No allocation is the best in every case, and the geometry makes explicit which assumption each one relies on.

These results have a limited scope. We assumed Gaussian returns and worked to leading order in the weak-predictability regime, and an allocation built on this geometry can fail for the three reasons given in the introduction. 
\begin{itemize}
\item The first is estimation: we took the covariances and the predictability as known, and how far the frame and the spectrum of $\Pit$ can be trusted once they are estimated is what sets the two budgets in practice. The two whitenings, the outer factors of the chain \eqref{eq:mv-schematic} that every allocation shares, are estimated as well, and their effect is not treated here. 
\item The second is regime change: we assumed stationarity, and every allocation calibrated on the past can fail when the covariances or the predictability change. 
\item 
The third is the choice of the modes to fund: even with exact parameters and a stable regime, not every canonical mode deserves capital, and isotropy spread over modes with negligible predictability is dilutive (\cref{rem:truncation,sec:example}). In population Mean-Variance has the largest Sharpe ratio by construction, and nothing here says how the allocations rank out of sample. 
\end{itemize}
The first and the third limitations are the subject of ongoing work. 

\section*{Disclosure statement}
The authors report no potential conflict of interest. The authors acknowledge the use of Grok (xAI) and Claude (Anthropic, 2026) as writing assistants for structuring, polishing exposition and \LaTeX{} formatting, and for help with some of the mathematical proofs. All mathematical results and intellectual content are the authors' own.

\newpage
\appendix
\crefalias{section}{appendix}\crefalias{subsection}{appendix}
\section{Appendix}\label{App}
\subsection{Exact variance and the weak predictability regime} \label{App:Variance}

Writing $w^\top r=s^\top L r = \sum_{i,a}L_{ai}r_is_a$ and applying Isserlis' theorem leads to:
\[ 
\Var[w^\top r]=\Tr(\Xib L\Om L^\top)+\Tr(\Pi L\Pi L). 
\]
In the whitened coordinates of \eqref{eq:cov}, the second term is $\tfrac{\sigma^2}{n}\Tr(M^2)$ with $M=\Pit T^\top$. By Cauchy--Schwarz, $|\Tr(M^2)|=|\langle M^\top,M\rangle_F|\le\|M\|_F^2$, and, by the operator-norm bound, $\|M\|_F\le\|\Pit\|_{\mathrm{op}}\|T\|_F=\psit_1\|T\|_F$. We then obtain:
\[
|\Tr(\Pi L\Pi L)|\le\psit_1^2\,\Tr(\Xib L\Om L^\top),
\]
with equality when $T$ is rank one along the leading canonical pair: the relative error is at most the squared largest canonical correlation. The PSD constraint on the joint covariance forces $\psit_k\le1$, so the relative error is always $\le1$ and $\ll1$ in the weak-predictability regime. 

With $L^\top=\tfrac{\sigma}{\sqrt n}\Om^{\ihalf}T\Xib^{\ihalf}$, $\Tr(L\Pi)=\tfrac{\sigma}{\sqrt n}\langle T,\Pit\rangle_F$ and $\Tr(\Xib L\Om L^\top)=\tfrac{\sigma^2}{n}\Tr(TT^\top)$, which is \eqref{eq:scores} once the second term is neglected.

\subsection{The canonical frame and the Geometric Mean are intrinsic}\label{app:intrinsic}

We consider any invertible linear redefinition $r'=Gr$, $s'=Js$ of the assets and signals, under which $\Om'=G\Om G^\top$, $\Xib'=J\Xib J^\top$, $\Pi'=G\Pi J^\top$, and $\Pit'=\Om'^{\ihalf}\Pi'\,\Xib'^{\ihalf}$. 

Then the matrices $R_B=\Om'^{\ihalf}G\,\Om^{\half}$ and $R_U=\Xib'^{\ihalf}J\,\Xib^{\half}$ are orthogonal, since $R_B R_B^\top=\Om'^{\ihalf}G\Om G^\top\Om'^{\ihalf}=I$, and likewise for $R_U$. A strategy $w=L^\top s$ is $w'=L'^\top s'$ with $L'=J^{-\top}L\,G^{-1}$, and since $\Om'^{\ihalf}G\,\Om=\Om'^{\half}G^{-\top}$ and $\Xib\,J^\top\Xib'^{\ihalf}=J^{-1}\Xib'^{\half}$, its whitened operator \eqref{eq:cov} is $T'=R_BTR_U^\top$. In the same way $\Pit'=R_B\Pit R_U^\top$, which is \cref{lem:redef}, so $\Pst'=\Pst$ and $(\Bt',\Ut')=(R_B\Bt,R_U\,\Ut)$. A portfolio $v'$ on the new assets is the portfolio $G^\top v'$ on the original ones, and $G^\top\Om'^{\ihalf}R_B=G^\top\Om'^{-1}G\,\Om^{\half}=\Om^{\ihalf}$. Applied to $\Bt_k$, this gives $G^\top\Om'^{\ihalf}\Bt'_k=\Om^{\ihalf}\Bt_k$, and likewise for signals; applied to $R_B^\top e_i$, it gives $G^\top\Om'^{\ihalf}e_i=\Om^{\ihalf}R_B^\top e_i$.

Uniqueness comes directly from the SVD of $\Pit$. 

The Geometric-Mean allocation is intrinsic for redefinitions that act on the assets and the predictor together, $r'=Gr$ and $p'=Gp$: since the geometric mean is congruence-covariant, $(AXA^\top)\#(AYA^\top)=A(X\#Y)A^\top$, the weights of \eqref{eq:GM} become $w'=G^{-\top}w$, and $w'^\top r'=w^\top r$. It is also ERP computed in a particular basis. Let $A=V^\top\Om^{\ihalf}$, with $V$ the eigenvectors of $\Om^{\ihalf}\Xib_p\Om^{\ihalf}$, so that $A\Om A^\top=I_n$ and $A\Xib_pA^\top=D$ is diagonal. In that basis $\Om^{\ihalf}\Xib_p^{\half}=D^{\half}$, whose polar factor is $I_n$, so the Geometric-Mean allocation and ERP coincide; by congruence-covariance the Geometric-Mean allocation in any other basis is the image of this one, and it is unique, as the polar factor of the invertible matrix $\Om^{\ihalf}\Xib_p^{\half}$.

\subsection{Effective number of bets across frames}\label{app:hill-min}

\begin{lemma}\label{lem:hill-min}
For every orthogonal $B\in O(n)$ and every $\alpha\ge0$, we have:
\begin{equation}\label{eq:hill-min}
N_\alpha(T)\le N_\alpha\bigl(\operatorname{diag}(B^\top TT^\top B)\bigr),
\end{equation}
with equality at $B=B_T$. Hence $N_\alpha(T)=\min_{B}N_\alpha(\operatorname{diag}(B^\top TT^\top B))$, and an allocation is isotropic if and only if $\operatorname{diag}(B^\top TT^\top B)$ is uniform for every $B$.
\end{lemma}
\begin{proof}
By the Schur--Horn theorem~\cite{Schur1923,Horn1954}, the diagonal of a symmetric matrix is majorized by its eigenvalues; applied to $B^\top TT^\top B$, whose eigenvalues are the $\sigma_k(T)^2$, the risk shares in the frame $B$ are majorized by the intrinsic shares $p_k$. Each $N_\alpha$ is Schur-concave~\cite{MOA} (the normalization to shares preserves majorization, both vectors having the same sum), which gives \eqref{eq:hill-min}. At $B=B_T$ the matrix $B^\top TT^\top B$ is diagonal and the two share vectors coincide. If $TT^\top \propto I_n$ then $B^\top TT^\top B \propto I_n$ for every $B$; conversely, uniform shares at $B=B_T$ mean a flat spectrum, which is isotropy by \cref{lem:isoloc}.
\end{proof}

\subsection{The proximity of~\cite{Benichou} and the Frobenius norm}\label{App:Mahalanobis}

For a centered vector $x$ of covariance $C$ and a linear map $A$, write $d_C(Ax,x)=\E[(Ax-x)^\top C^{-1}(Ax-x)]$ for the Mahalanobis distance of~\cite[Eq.~(12)]{Benichou}.

\begin{lemma}[Proximity]\label{lem:proximity}
Let $p$ be a predictor with covariance $\Xib_p$, let $M=\Om^{\ihalf}\Xib_p^{\half}$ be the operator of the Mean-Variance allocation \eqref{eq:MV-Benichou} in whitened coordinates, and let $T\in O(n)$ be an isotropic allocation, $w\propto\Om^{\ihalf}T\,\Xib_p^{\ihalf}p$.
\begin{enumerate}[label=(\roman*)]
\item In the natural basis, $d_\Om(R\,\Om^{\ihalf}r,\,r)=\|R\,\Om^{\ihalf}-I_n\|_F^2$ for $R\in O(n)$, the Frobenius distance between the whitened basis and the natural one. It is minimized at $R=I_n$, and likewise for the predictor. This is the choice of~\cite{Benichou}, made in each space separately.
\item In whitened return coordinates the predictor is $p_b=\Om^{\ihalf}p$, of covariance $\Xib_b=\Om^{\ihalf}\Xib_p\Om^{\ihalf}$, and the allocation puts $T\,\Xib_p^{\ihalf}p$ in its place. Then $d_{\Xib_b}(T\,\Xib_p^{\ihalf}p,\,p_b)=\|M^{-1}T-I_n\|_F^2$.
\item In whitened predictor coordinates the returns are $r_u=\Xib_p^{\ihalf}r$, of covariance $\Om_u=\Xib_p^{\ihalf}\Om\,\Xib_p^{\ihalf}$, and the allocation puts $T^\top\Om^{\ihalf}r$ in their place. Then $d_{\Om_u}(T^\top\Om^{\ihalf}r,\,r_u)=\|TM^\top-I_n\|_F^2=\|T-M\|_F^2$.
\end{enumerate}
The distances (ii) and (iii) are both minimized over $O(n)$ at $T=\polar(M)=T_{\mathrm{GM}}$, and at $T=I_n$ if and only if $\Om$ and $\Xib_p$ commute.
\end{lemma}
\begin{proof}
For any $A$, $d_C(Ax,x)=\Tr[C^{-1}(A-I)\,C\,(A-I)^\top]$. (i) With $C=\Om$ and $A=R\,\Om^{\ihalf}$ this is $\Tr\Om^{-1}+n-2\Tr(R\,\Om^{\ihalf})=\|R\,\Om^{\ihalf}-I_n\|_F^2$, and $\Tr(R\,\Om^{\ihalf})\le\Tr\Om^{\ihalf}$. (ii) Here $C=\Xib_b=MM^\top$ and $A=TM^{-1}$, so $(A-I)M=T-M$ and the distance is $\Tr[M^{-\top}M^{-1}(T-M)(T-M)^\top]=\|M^{-1}T-I_n\|_F^2$. (iii) Here $C=\Om_u=(M^\top M)^{-1}$ and $A=T^\top M$, so $(A-I)M^{-1}=T^\top-M^{-1}$ and the distance is $\|M(T^\top-M^{-1})\|_F^2=\|MT^\top-I_n\|_F^2$, which is $\|T-M\|_F^2$ since $T$ is orthogonal. Expanding, (ii) is $n+\|M^{-1}\|_F^2-2\langle T,M^{-\top}\rangle_F$ and (iii) is $n+\|M\|_F^2-2\langle T,M\rangle_F$, maximized over $O(n)$ at the polar factors of $M^{-\top}$ and of $M$ by von Neumann's inequality. With $M=WH$ a polar decomposition, $M^{-\top}=WH^{-1}$, so both are $W=T_{\mathrm{GM}}$, unique since $M$ is invertible; and $W=I_n$ exactly when $M$ is symmetric, that is when $\Om$ and $\Xib_p$ commute.
\end{proof}

In natural coordinates the distance of (iii) is a Mahalanobis form on both sides: for $A\in\R^{n\times m}$, $\|\Om^{\ihalf}A\,\Xib^{\ihalf}\|_F^2=\Tr(\Om^{-1}A\,\Xib^{-1}A^\top)$ by cyclicity.

\subsection{The Isotropic-Mean (\cref{thm:IM})}\label{app:IM}

\emph{Isotropic operators.} $TT^\top\propto I_n$ iff all $n$ singular values are equal, i.e.\ $T$ is proportional to a partial isometry; the scale being immaterial, take $TT^\top=I_n$.
\emph{(i) Nearest partial isometry.} Maximize $\Tr(T^\top\Pit)$ over $TT^\top=I_n$. Von Neumann's trace inequality~\cite{vonNeumann} gives
$\Tr(T^\top\Pit)\le\sum_k\psit_k$, equality iff $T,\Pit$ share singular vectors; $T=\Bt\Ut_{\to n}^\top$
achieves it and satisfies $TT^\top=I_n$. Equivalently $\|T-\Pit\|_F^2=\|T\|_F^2-2\Tr(T^\top\Pit)+\|\Pit\|_F^2$
with $\|T\|_F^2=n$ constant, so minimizing distance is maximizing alignment. The same nearness holds in \emph{every} unitarily invariant norm, not only Frobenius (Fan--Hoffman~\cite{FanHoffman} for the square/unitary case, and the polar-decomposition nearness literature~\cite{Higham86,Higham,Mirsky} for the rectangular partial-isometry case, $m\ge n$), so optimal alignment is not an artifact of the chosen norm. 
This all-norms invariance is distinct from the $q$-invariance of the proximity family of \cref{Sec:SignalLinear}: the former varies the \emph{shape} of the norm (the unitarily invariant family), the latter the quadratic \emph{weight} (a weighted-Frobenius family); the two meet only at plain Frobenius ($q=0$) and neither implies the other. 
The identity $\Bt\Ut_{\to n}^\top=(\Pit\Pit^\top)^{\ihalf}\Pit$ holds when $\psit_n>0$.
\emph{(ii) Geometric mean.} With $z=\Pi\Xib^{-1}s$, $\Gamma=\Pi\Xib^{-1}\Pi^\top$, one has
$\Om^{\ihalf}\Gamma\Om^{\ihalf}=\Pit\Pit^\top$, so the IM operator on $z$ is
$X_{\mathrm{IM}}=\Om^{\ihalf}(\Pit\Pit^\top)^{\ihalf}\Om^{\ihalf}$ and
$X_{\mathrm{IM}}z=\Om^{\ihalf}\Bt\Ut_{\to n}^\top\Xib^{\ihalf}s\propto w_{\mathrm{IM}}$. Since
$X_{\mathrm{IM}}^{-1}=\Om^{\half}(\Om^{\ihalf}\Gamma\Om^{\ihalf})^{\half}\Om^{\half}=\Om\#\Gamma$, we get,
using $(A\#B)^{-1}=A^{-1}\#B^{-1}$, that $X_{\mathrm{IM}}=(\Om\#\Gamma)^{-1}=\Om^{-1}\#\Gamma^{-1}$, symmetric and order-independent, the unique positive solution of
$X\Om X=\Gamma^{-1}$.
\emph{(iii) Equal weights.} $\Bt\Ut_{\to n}^\top=\sum_k\Bt_k\Ut_k^\top$ assigns weight $1$ to each
canonical portfolio.

\subsection{Principal Portfolios (\cref{thm:PP})}\label{app:PP}
Operator and nuclear norms are dual:
$\max_{\|X\|_{\mathrm{op}}\le1}\langle X,\Pit\rangle_F=\|\Pit\|_*=\sum_k\psit_k$, attained at the polar factor $X=\Bt\Ut_{\to n}^\top$. Taking $X=T$ yields the Isotropic-Mean.

\subsection{IRMV and its generalizations}\label{app:irmv}
 
We prove \cref{thm:irmv} and \cref{cor:alpha} together. Let $\phi:[0,\infty)\to\R$ be continuous, strictly convex, with $\phi(x)/x\to\infty$, and consider
\begin{equation}\label{eq:F-general}
F(T)=\tfrac{1}{\sqrt n}\Tr(T^\top\Pit)-\tfrac{\gamma}{2n}\Tr(TT^\top)-\tfrac{\lambda}{4n}\sum_k\phi\bigl(\sigma_k(T)^2\bigr),\qquad \lambda>0,\ \gamma\in\R .  %
\end{equation}
The anisotropy penalty of \eqref{eq:irmv} is $\phi(x)=(x-1)^2$; the order-$\alpha$ penalty of \cref{cor:alpha} is $\phi(x)=x^\alpha$ for $\alpha>1$ and $\phi(x)=x\ln x$ for $\alpha=1$ (see the last paragraph for the reduction).
 
\emph{Step 1: the canonical frame.} Let $\Tt=\Bt^\top T\Ut$, with rows $\Tt_k\in\R^m$ and row norms $\rho_k=\|\Tt_k\|_2$. By \eqref{eq:svd} and orthogonal invariance, $\Tr(T^\top\Pit)=\sum_k\psit_k\Tt_{kk}$, $\Tr(TT^\top)=\sum_k\rho_k^2$, and the $\sigma_k(T)^2$ are the eigenvalues of $\Tt\Tt^\top$, whose diagonal is $(\rho_k^2)$.
 
\emph{Step 2: the row-norm bound.} Three inequalities, each with its equality case:
\begin{enumerate}[label=(\roman*),itemsep=1pt]
\item $\psit_k\Tt_{kk}\le\psit_k\rho_k$, with equality iff $\Tt_k=\rho_ke_k^\top$ (when $\psit_k>0$);
\item the variance term is exactly $\sum_k\rho_k^2$;
\item $\sum_k\phi(\sigma_k^2)\ge\sum_k\phi(\rho_k^2)$: by the Schur--Horn theorem~\cite{Schur1923,Horn1954} the diagonal of $\Tt\Tt^\top$ is majorized by its spectrum, and $x\mapsto\sum_k\phi(x_k)$ is strictly Schur-convex~\cite{MOA}; equality iff the rows of $\Tt$ are pairwise orthogonal.
\end{enumerate}
Hence, with
\begin{equation}\label{eq:fk}
f_k(\rho)=\tfrac{1}{n}\Bigl[\zeta_k\rho-\tfrac{\gamma}{2}\rho^2-\tfrac{\lambda}{4}\phi(\rho^2)\Bigr],\qquad \zeta_k=\sqrt n\,\psit_k ,
\end{equation}
every $T$ satisfies
\begin{equation}\label{eq:sandwich}
F(T)\le\sum_k f_k(\rho_k)\le\sum_k\max_{\rho\ge0}f_k(\rho).
\end{equation}
Von Neumann's inequality is not used; the only inequality on the return is $|\Tt_{kk}|\le\rho_k$, which is why the non-concave penalty causes no difficulty.
 
\begin{remark}[Other spectral penalties]\label{rem:schur}
Item (iii) is the only place where the form of the penalty enters, and it uses only that the penalty is a strictly Schur-convex function of the spectrum, additively separable or not. It therefore holds for $-\ln N_\alpha$ at every order of \eqref{eq:hill}, the entropy included, the normalization to shares preserving majorization; and with it the conclusion of Step~4 that every maximizer is diagonal in the canonical frame.
\end{remark}
 
\emph{Step 3: the scalar problems.} Each $f_k$ is continuous and tends to $-\infty$, so it has a maximizer $\theta_k\ge0$, which satisfies $\zeta_k=\gamma\theta_k+\tfrac{\lambda}{2}\theta_k\phi'(\theta_k^2)$ when $\theta_k>0$. For the anisotropy, $\phi'(x)=2(x-1)$ and this is the cubic \eqref{eq:cubic}, $\chi_k(\theta)=\lambda\theta^3+(\gamma-\lambda)\theta-\zeta_k=0$. On $(0,\infty)$, $\chi_k$ is strictly convex, $\chi_k(0)=-\zeta_k<0$ and $\chi_k\to+\infty$, so it has exactly one positive root, whatever the sign of $\gamma-\lambda$; $f_k$ increases before it and decreases after it, so $\theta_k$ is the unique maximizer and $\theta_k>0$. Raising $\zeta_k$ lowers $\chi_k$ pointwise and moves the root right, so $\theta_1\ge\cdots\ge\theta_n$.
For $\phi(x)=x^\alpha$, $\alpha>1$, the stationarity condition is $\zeta_k=\gamma\theta+\tfrac{\lambda\alpha}{2}\theta^{2\alpha-1}$, which is \eqref{eq:alpha-profile} with $\eta=\lambda\alpha/2$; for $\phi(x)=x\ln x$ it is $\zeta_k=\theta\,(c+\lambda\ln\theta)$ with $c=\gamma+\lambda/2$, solved by $\theta_k=\exp\bigl(W\bigl(\tfrac{\zeta_k}{\lambda}e^{c/\lambda}\bigr)-\tfrac{c}{\lambda}\bigr)$ with $W$ the principal branch of the Lambert function. In both, the right side tends to $0$ at $0$, is strictly convex on $(0,\infty)$ and tends to $+\infty$, so the same argument applies whatever the sign of $\gamma$: a unique positive root, increasing in $\zeta_k$.
 
\emph{Step 4: attainment and uniqueness.} Let $T_\star=\Bt[\operatorname{diag}(\theta)\mid0]\Ut^\top=\sum_k\theta_k\Bt_k\Ut_k^\top$. Its rows in the canonical frame are $\theta_ke_k^\top$, so (i) and (iii) are equalities and $F(T_\star)=\sum_k\max f_k\ge F(T)$ for every $T$: $T_\star$ is a global maximizer, diagonal in the canonical frame, with $w\propto\sum_k\theta_k\wt w_k$. Conversely, a global maximizer forces equality throughout \eqref{eq:sandwich}: $f_k(\rho_k)=\max f_k$ gives $\rho_k=\theta_k$ when the scalar maximizer is unique, and equality in (i) gives $\Tt_k=\theta_ke_k^\top$. Under $\psit_n>0$ the maximizer is therefore unique. (If $\psit_k=0$, the direction of row $k$ is free among directions orthogonal to the other rows; its norm is $0$ when $\gamma\ge\lambda$ and $\sqrt{1-\gamma/\lambda}$ otherwise, and the singular subspaces of $\Pit$ are still shared.)
 
\emph{Step 5: the limits of the cubic.} As $\lambda\to0$, \eqref{eq:cubic} tends to $\gamma\theta_k=\zeta_k$, so $\theta_k\propto\psit_k$: Mean-Variance. As $\lambda\to\infty$, dividing by $\lambda$ gives $\theta_k^3-\theta_k\to0$, and by continuity of the positive root in the coefficients $\theta_k\to1$: the Isotropic-Mean.
 
\emph{The budgets.} Consider the constrained problem: maximize $\Tr(T^\top\Pit)$ subject to $\tfrac1n\Tr(TT^\top)\le1$ and a diversification floor, $I(T)\le2\tau$ for \cref{thm:irmv} or $N_\alpha(T)\ge\nu$ for \cref{cor:alpha}, with $\tau>0$ and $\nu<n$. Both floors are Schur-convex constraints on the spectrum, so by (i) and (iii) of Step~2, replacing a feasible $T$ by $\Bt[\operatorname{diag}(\rho)\mid0]\Ut^\top$ keeps the variance and the floor and does not lower the return: the problem reduces to the row norms. In the variables $x_k=\rho_k^2$ it is a convex program. The objective $\sum_k\zeta_k\sqrt{x_k}$ is strictly concave, the variance budget $\sum_kx_k\le n$ is linear, and the floor is $c(x)\le0$ with $c$ convex,
\[
c(x)=\tfrac1n\sum_k\bigl(x_k-\bar x\bigr)^2-2\tau\qquad\text{or}\qquad c(x)=\|x\|_\alpha-\nu^{-(\alpha-1)/\alpha}\sum_kx_k ,
\]
the second because $N_\alpha\ge\nu$ is $\sum_kp_k^\alpha\le\nu^{1-\alpha}$ for $\alpha>1$. The maximizer therefore exists and is unique, and since $x=\tfrac12(1,\dots,1)$ satisfies both constraints strictly, the Karush--Kuhn--Tucker conditions characterize it. The variance budget binds: the first $c$ is unchanged by a common shift of the $x_k$ and the second by a common scaling, and both raise the objective. Every $x_k$ is positive: if $x_k=0<x_j$, moving a small mass $\varepsilon$ from $j$ to $k$ lowers $c$ to first order and raises the objective by $\zeta_k\sqrt\varepsilon-O(\varepsilon)$. With multipliers $a,b\ge0$ and $\theta_k=\sqrt{x_k}$, stationarity on $\sum_kx_k=n$ gives
\[
\frac{\zeta_k}{2\theta_k}=a+\frac{2b}{n}\bigl(\theta_k^2-1\bigr)\qquad\text{or}\qquad
\frac{\zeta_k}{2\theta_k}=a+b\Bigl[\Bigl(\frac{x_k}{\|x\|_\alpha}\Bigr)^{\alpha-1}-\nu^{-(\alpha-1)/\alpha}\Bigr],
\]
that is, the cubic \eqref{eq:cubic} with $(\gamma,\lambda)=(2a,\,4b/n)$, or \eqref{eq:alpha-profile} with $\gamma=2a-2b\,\nu^{-(\alpha-1)/\alpha}$ and $\eta=2b\,\|x\|_\alpha^{1-\alpha}$. The constrained optimum is thus the $T_\star$ of Step~4 at these multipliers; when the floor is slack, $b=0$ and it is Mean-Variance, which is the case $\tau\ge\tau^+$. In \eqref{eq:alpha-profile} the coefficient $\gamma$ can be negative, and by Step~3 every weight then exceeds $(-\gamma/\eta)^{1/(2\alpha-2)}$: this is the floor of \cref{sec:IRMV}, equal to $\sqrt{1-\gamma/\lambda}$ for the cubic. Along either profile $\zeta_k/\theta_k$ increases with $\theta_k$, so the weights are more even than the $\psit_k$. For $\alpha=\infty$ the floor is the set of linear constraints $x_k\le\tfrac1\nu\sum_jx_j$, and the same conditions give $\theta_k=\zeta_k/\gamma$ where it is slack and $\theta_k=\sqrt{n/\nu}$ where it binds; for $\alpha=1$ it is $\sum_kx_k\ln\bigl(x_k/\sum_jx_j\bigr)+\ln\nu\sum_kx_k\le0$, again convex, and the same conditions give the entropy profile of Step~3.

\subsection{Schatten norms (\cref{rem:schatten})}\label{app:schatten}

Let $\|T\|_p=(\sum_k\sigma_k(T)^p)^{1/p}$ for $p\in[1,\infty]$, and write $p^\ast=p/(p-1)$ for the conjugate exponent.

\emph{Effective number of bets.} The risk shares of $T$ are $\sigma_k(T)^2/\|T\|_2^2$, so their powers sum to $(\|T\|_{2\alpha}/\|T\|_2)^{2\alpha}$ and, by \eqref{eq:hill},
\[
N_\alpha(T)=\Bigl(\frac{\|T\|_2}{\|T\|_{2\alpha}}\Bigr)^{2\alpha/(\alpha-1)},\qquad N_\infty(T)=\frac{\|T\|_2^2}{\|T\|_\infty^2}.
\]
At unit variance, $\|T\|_2^2=n$, the floor $N_\alpha(T)\ge\nu$ is therefore $\|T\|_{2\alpha}\le\sqrt n\,\nu^{-(\alpha-1)/(2\alpha)}$. For the order $2$, $\tfrac1n\|TT^\top-I_n\|_F^2=\tfrac1n\bigl(\|T\|_4^4-2\|T\|_2^2+n\bigr)$, which is $\|T\|_4^4/n-1$ at unit variance, so that $I(T)\le2\tau$ is $\|T\|_4^4\le n(1+2\tau)$.

\emph{One Schatten budget.} For $p\in(1,\infty)$, von Neumann's inequality and H\"older's inequality give
\[
\langle T,\Pit\rangle_F\le\sum_k\sigma_k(T)\,\psit_k\le\|T\|_p\,\|\Pit\|_{p^\ast},
\]
with equality if and only if $T$ shares the singular vectors of $\Pit$ and $\sigma_k(T)^p\propto\psit_k^{\,p^\ast}$, that is $\sigma_k(T)\propto\psit_k^{\,1/(p-1)}$. Hence
\[
\max_{\|T\|_p\le c}\langle T,\Pit\rangle_F=c\,\|\Pit\|_{p^\ast},\qquad T=\Bt\,[\operatorname{diag}(\theta)\mid0]\,\Ut^\top,\quad \theta_k\propto\psit_k^{\,1/(p-1)} .
\]
This is Proposition~11(i) of~\cite{KMP} without the rank constraint, with $\Pit$ in place of their prediction matrix. At $p=2$ it is $T\propto\Pit$, Mean-Variance, and as $p\to\infty$ the profile is flat, the Isotropic-Mean (\cref{thm:PP}). Its Sharpe ratio is $\sum_k\psit_k^{\,p^\ast}\big/\bigl(\sum_k\psit_k^{\,2(p^\ast-1)}\bigr)^{1/2}$, which is $\|\Pit\|_2$ at $p=2$ and $\|\Pit\|_1/\sqrt n$ as $p\to\infty$.

\emph{Relation with \cref{cor:alpha}.} With $p=2\alpha$ the profile satisfies $\eta\,\theta_k^{2\alpha-1}=\zeta_k$ for some $\eta>0$, which is \eqref{eq:alpha-profile} with $\gamma=0$. Rescaled to unit variance, it solves the constrained problem of \cref{app:irmv} at the floor $\nu=N_\alpha(\theta)$: with $x_k=\theta_k^2$ one has $\zeta_k/(2\theta_k)=\tfrac\eta2\,x_k^{\alpha-1}$, so the stationarity condition of that problem holds with the multipliers $b=\tfrac\eta2\|x\|_\alpha^{\alpha-1}>0$ and $a=b\,\nu^{-(\alpha-1)/\alpha}>0$, both budgets bind, and the program is convex. For $\alpha=2$ the profile is $\lambda\theta_k^3=\zeta_k$, the cubic \eqref{eq:cubic} with $\gamma=\lambda$.

\subsection{Proofs of the propositions}\label{app:props}

\begin{proof}[Proof of \cref{prop:calibration}]
Let $\Pit_p=WP$ be a polar decomposition, with $W$ orthogonal and $P=(\Pit_p^\top\Pit_p)^{\half}$, and let $(e_k,\psit_k)$ be the eigenvectors and eigenvalues of $P$, the $\psit_k\ge0$ being the singular values of $\Pit_p$, that is the canonical correlations of $p$. With $Q=T^\top W$ orthogonal, $\Tr(T^\top\Pit_p)=\Tr(QP)=\sum_k\psit_k\,e_k^\top Qe_k\le\sum_k\psit_k=\sqrt n\,S_{\mathrm{IM}}$ by \eqref{eq:IM-Shp}, since $e_k^\top Qe_k\le1$. Equality holds if and only if $Qe_k=e_k$ whenever $\psit_k>0$, that is $T^\top\Pit_p=QP=P$. Finally, a symmetric positive semidefinite $S=T^\top\Pit_p$ satisfies $S^2=S^\top S=\Pit_p^\top\Pit_p=P^2$, hence $S=P$ by uniqueness of the positive semidefinite square root.
\end{proof}

\begin{proof}[Proof of \cref{prop:ema}]
By \eqref{eq:TF-matrices-general} of \cref{App:TF-matrices}, $\Xib_p=\Om+2a\,\mathcal G(a)$ and $\Pi_p=\sqrt{1-a^2}\,\mathcal G(a)$, which gives the identity \eqref{eq:ema-identity}. Let $M=\Om^{\ihalf}\Xib_p^{\half}=T_{\mathrm{GM}}H$ be its polar decomposition. Then $\Om^{\half}\Xib_p^{\ihalf}=M^{-\top}=T_{\mathrm{GM}}H^{-1}$, so $\Pit_p=\kappa_a(M-M^{-\top})=\kappa_a\,T_{\mathrm{GM}}(H-H^{-1})$. The matrix $H-H^{-1}$ is symmetric with eigenvalues $h_k-1/h_k$, and $h_k^2$ are the eigenvalues of $\Om^{-1}\Xib_p$: this gives the canonical correlations, and $\Om^{-1}\Pi_p\Xib_p^{-1}=\kappa_a(\Om^{-1}-\Xib_p^{-1})$, which is (i). When no $h_k$ equals one, $H-H^{-1}=\operatorname{sgn}(H-H^{-1})\,|H-H^{-1}|$ is a polar decomposition with an invertible positive factor, so the polar factor of $\Pit_p$ is $T_{\mathrm{GM}}\operatorname{sgn}(H-H^{-1})$, which is (ii) by \cref{thm:IM}(i). If $\Xib_p\succeq\Om$, then $h_k\ge1$ and $\operatorname{sgn}(H-H^{-1})=I_n$; if $\Xib_p\preceq\Om$, it is $-I_n$ and $\Tr(T_{\mathrm{GM}}^\top\Pit_p)=-\|\Pit_p\|_*$. The general case replaces $H-H^{-1}$ by $c_1H-c_2H^{-1}$.
\end{proof}

\begin{proof}[Proof of \cref{prop:arp}]
With $\Om=I_n$, \eqref{eq:ema-identity} gives $\Xib_p=I_n+\Pi_p/\kappa_a$, so $\Pi_p$ is symmetric and commutes with $\Xib_p$, and $\Pit_p=\Pi_p\Xib_p^{\ihalf}$ has the same eigenvectors, with eigenvalues $\kappa_a(h_k^2-1)/h_k=\kappa_a(h_k-1/h_k)$, nonnegative since $h_k\ge1$. Solving for $h_k>0$ gives \eqref{eq:arp-weights}.
\end{proof}

\begin{proof}[Proof of \cref{prop:two-budgets}]
At unit risk, $\|T-R\|_F^2=n-2\langle T,R\rangle_F+\|R\|_F^2$, so the frame budget is the linear constraint $\langle T,R\rangle_F\ge\frac12(n+\|R\|_F^2)-\delta$, and its multiplier adds $\mu R$ to the linear term of the Lagrangian. With the multiplier $\lambda$ of the isotropy budget and $\gamma$ for the risk, the Lagrangian is, up to the normalization of the multipliers, the objective \eqref{eq:irmv} with $\Pit+\mu R$ in place of $\Pit$. The proof of \cref{thm:irmv} uses only a singular value decomposition of that matrix, so $T(\mu,\lambda)$ is a global maximizer of the Lagrangian. A global maximizer of the Lagrangian with nonnegative multipliers $\mu$ and $\lambda$ solves the constrained problem at the values of the constraints it attains.
\end{proof}

\section{Covariances of moving averages}\label{App:TF-matrices}

For stationary returns $r_t$ with autocovariances $C_j=\E[r_tr_{t-j}^\top]$, let $\mathcal G(a)=\sum_{j\ge1}a^{j-1}C_j$ and let $s^{a}_t=\sqrt{1-a^2}\sum_{j\ge1}a^{j-1}r_{t-j}$. Then $\E[r_t\,s_t^{a\top}]=\sqrt{1-a^2}\,\mathcal G(a)$. For two moving averages,
\begin{equation}
\E\bigl[s^{a}_t s_t^{a'\top}\bigr]=\sqrt{(1-a^2)(1-a'^2)}\sum_{j,l\ge1}a^{j-1}a'^{\,l-1}\,\E\bigl[r_{t-j}\,r_{t-l}^\top\bigr],
\end{equation}
and $\E[r_{t-j}r_{t-l}^\top]$ is $C_{l-j}$ for $l\ge j$ and $C_{j-l}^\top$ for $j>l$. The terms $l=j$ sum to $C_0/(1-aa')$, the terms $l=j+d$ with $d\ge1$ to $a'\,\mathcal G(a')/(1-aa')$, and the terms $j=l+d$ to $a\,\mathcal G(a)^\top/(1-aa')$. Hence
\begin{equation}\label{eq:TF-matrices-general}
\E\bigl[s^{a}_t s_t^{a'\top}\bigr]=\rho_{aa'}\bigl[C_0+a\,\mathcal G(a)^\top+a'\,\mathcal G(a')\bigr],\qquad \rho_{aa'}=\frac{\sqrt{(1-a^2)(1-a'^2)}}{1-aa'} ,
\end{equation}
with $\rho_{aa'}$ the correlation of the two moving averages on white returns.

For a single moving average, $a'=a$ and $p_t=s^a_t$, this gives $\Xib_p=\Om+a\bigl(\mathcal G(a)+\mathcal G(a)^\top\bigr)$ and $\Pi_p=\sqrt{1-a^2}\,\mathcal G(a)$. Hence $\tfrac12(\Pi_p+\Pi_p^\top)=\kappa_a(\Xib_p-\Om)$ with $\kappa_a=\sqrt{1-a^2}/(2a)$, whatever the autocovariances, and $\Pi_p=\kappa_a(\Xib_p-\Om)$ when $\mathcal G(a)$ is symmetric, in particular when every $C_j$ is. The antisymmetric part of $\Pi_p$ is $\tfrac12\sqrt{1-a^2}\,\bigl(\mathcal G(a)-\mathcal G(a)^\top\bigr)$, which does not appear in $\Xib_p$.

\end{document}